\documentclass[a4paper,11pt]{article}
\usepackage{jcappub} 
\usepackage{graphicx}
\usepackage{subcaption}
\usepackage{amsmath}
\usepackage[table]{xcolor}
\usepackage{tikz}
\usepackage{colortbl}
\usepackage{enumitem}
\usepackage{comment}
\usepackage{orcidlink}

\definecolor{191970}{HTML}{191970}
\definecolor{1e90ff}{HTML}{1e90ff}
\definecolor{3cb371}{HTML}{3cb371}
\definecolor{dc143c}{HTML}{dc143c}
\definecolor{7b68ee}{HTML}{7b68ee}
\definecolor{87cefa}{HTML}{87cefa}
\definecolor{FFDAB9}{HTML}{FFDAB9}
\definecolor{90ee90}{HTML}{90ee90}
\definecolor{ffd700}{HTML}{ffd700}
\definecolor{4682B4}{HTML}{4682B4}
\definecolor{40e0d0}{HTML}{40e0d0}
\definecolor{3CB371}{HTML}{3CB371}
\definecolor{FFA07A}{HTML}{FFA07A}
\definecolor{556B2F}{HTML}{556B2F}
\definecolor{F0E68C}{HTML}{F0E68C}
\definecolor{A52A2A}{HTML}{A52A2A}
\definecolor{B0C4DE}{HTML}{B0C4DE}
\definecolor{5F9EA0}{HTML}{5F9EA0}
\definecolor{E9967A}{HTML}{E9967A}
\definecolor{ff6347}{HTML}{ff6347}
\definecolor{4682b4}{HTML}{4682b4}
\definecolor{1f77b4}{HTML}{1f77b4}

\title{SIG4: A Public SIDM Simulation Package Based on \textsc{GADGET-4}}

\author{Haoyu Sang,\orcidlink{0009-0004-0344-9492}}
\author{Demao Kong,\orcidlink{0000-0003-1723-8691}}
\author{Simeon Bird,\orcidlink{0000-0001-5803-5490}}
\author{Hai-Bo Yu\orcidlink{0000-0002-8421-8597}}
\affiliation{Department of Physics and Astronomy, University of California, Riverside, CA 92521, USA}
\emailAdd{hsang012@ucr.edu}
\emailAdd{dkong012@ucr.edu}
\emailAdd{sbird@ucr.edu}
\emailAdd{haiboyu@ucr.edu}

\abstract{
We present SIG4, a new self-interacting dark matter (SIDM) simulation module implemented in \textsc{Gadget-4}. SIG4 adopts a modified cumulative-probability neighbor-sampling algorithm, a root-worker parallelization framework for multi-rank execution, and a stochastic scheme to account for multiple scattering events involving a single particle within one timestep. It supports both constant and velocity-dependent scattering cross sections. We validate SIG4 against analytical predictions and existing SIDM simulations. For velocity-dependent cross sections, SIG4 can be up to one order magnitude faster than an existing SIDM implementation based on \textsc{Gadget-2}. We find that halo evolution depends not only on the total scattering rate but also on the choice of scattering partners. We further investigate the impact of multiple scatterings on energy conservation and find that it depends on the multiple-scattering tolerance, particularly during deep core collapse. These results highlight the importance of neighbor selection and multiple-scattering treatment in N-body SIDM simulations. The SIG4 simulation package provides an efficient tool for studying SIDM across a broad range of models and halo mass scales and is publicly available at {\texttt{https://github.com/hchjm100/sig4}}.
}

\begin{document}
\maketitle
\flushbottom

\section{Introduction}
Dark matter constitutes approximately $26\%$ of the total energy density of the Universe, yet its particle nature remains unknown \citep{pdg2022}. In the standard model of cosmic structure formation, dark matter consists of cold, collisionless particles. This cold dark matter (CDM) model has been remarkably successful in explaining the large-scale structure of the Universe~\cite{Planck:2018vyg,Springel:2006vs} and the overall properties of galaxies~\cite{Vogelsberger:2014kha,Pillepich:2017jle,Hopkins:2013vha}. On small scales, however, whether the CDM model can reproduce the diversity of matter distributions in the inner regions of galaxies remains an open question (e.g.,~\cite{KuziodeNaray:2009oon,Oman:2015xda,Kaplinghat:2019dhn}). The interpretation of these observations is complicated by baryonic physics, which can also affect the inner structure of galaxies~\cite{Governato:2009bg,DiCintio:2014xia,Read:2018fxs,Lazar:2020pjs,Cruz:2025wfz,ManceraPina:2026rmn}; see~\cite{Sales:2022ich} for a review.

In the self-interacting dark matter (SIDM) model \citep{PhysRevLett.84.3760,TULIN20181}, dark matter particles interact through short-range forces~\cite{Feng:2009hw,Tulin:2013teo,Kaplinghat:2015aga}, transporting heat across different regions of a halo. Unlike CDM halos, SIDM halos undergo continuous gravothermal evolution. Initially, collisions transport heat from the hotter outer regions to the cooler center, flattening the central density profile~\cite{Burkert2000,KochanekWhite2000,Yoshida2000,Dave2001,Rocha2013,Vogelsberger2012}. The halo can subsequently enter gravothermal collapse, during which the direction of heat transport reverses and the central density increases over time~\cite{Balberg:2002ue,Koda:2011yb}. At a given redshift, different halos can therefore occupy different stages of gravothermal evolution and exhibit a wide range of inner densities, depending on their cross sections, concentrations~\cite{Essig:2018pzq}, and tidal environments~\cite{Nishikawa:2019lsc,Sameie:2019zfo,Zeng:2021ldo}. Thus, a generic prediction of SIDM is a greater diversity of inner halo densities than in CDM~\cite{Turner:2020vlf,Correa:2022dey,Yang:2022mxl,Nadler:2023nrd,Fischer:2023lvl,Nadler:2025jwh}. This diversity spans both low-density halos that may explain diffuse galaxies~\cite{Nadler:2023nrd,ManceraPina:2024ybj,Zhang:2024ggu,Ohana:2026bwl} and core-collapsed halos with higher central densities than their CDM counterparts. The latter may explain the dense, low-mass perturbers inferred from strong gravitational lensing~\cite{Vegetti:2009cz,Minor:2020hic,Nadler:2023nrd,Enzi:2024ygw,Tajalli:2025qjx,Kong:2025sqx,Yu:2025tmp,Vegetti:2026mmx,Zhang:2026gur,vandenBosch:2026apa,Gilman:2026qgr,Tekverk:2026slk}, stellar streams~\cite{Bonaca:2018fek,Zhang:2024fib,Fischer:2025rky}, and dwarf galaxies~\cite{Roberts:2024uyw,Kong:2025irr,Fischer:2026ryr}. Importantly, SIDM core collapse is robust against baryonic feedback~\cite{Kong:2026piq}, making it a potentially distinctive signature of SIDM. Furthermore, SIDM thermalization couples the dark matter and baryonic distributions~\cite{Kaplinghat:2013xca}, potentially explaining the rotation curves of spiral galaxies in which baryons are dynamically important~\cite{Kamada:2016euw,Creasey:2017qxc,Ren:2018jpt,Zentner:2022xux,Jia:2026ocr}.

N-body simulations are essential for modeling the formation and evolution of SIDM halos, and Monte Carlo algorithms are commonly used to model dark matter collisions~\cite{Burkert2000,KochanekWhite2000,Yoshida2000,Dave2001} (see~\cite{Huo:2019yhk,Fischer:2026myg} for an exception). A key component of these algorithms is the calculation of the scattering probability between a particle and its potential scattering partners. Existing SIDM implementations differ primarily in how they calculate these probabilities and identify scattering partners. For example, pairwise methods assign scattering probabilities directly to particle pairs based on the overlap of their smoothing kernels, providing a discrete realization of the collisional Boltzmann equation~\citep{Rocha2013,Banerjee:2019bjp,Fischer:2020uxh,Correa:2020qam,Fischer:2022rko,Arido:2024hfk}. A recent public release of an SIDM implementation based on this approach is described in~\cite{Fischer:2026lwx} and is built upon~\textsc{OpenGadget3}~\citep{Dolag:2026xkw}. The method developed by~\cite{Vogelsberger2012} evaluates the scattering probabilities between a particle and its neighbors using a {\it single} smoothing kernel. If a scattering event occurs, the partner is selected from the neighbor list according to the corresponding cumulative probability. This method has been adopted, with various modifications, in simulations~\cite{Robertson:2016xjh,Robertson:2016qef,YangYu2022,Nadler:2024kyz,Despali:2025koj,Gutcke:2025dtq,Yang:2025xsp,van_den_Bosch_2026,vandenBosch:2026iyn,Cruz:2026wyv,Yang:2026vpq}. It has also been adapted for an SIDM implementation~\cite{Zier2026} in~\textsc{Arepo-2}~\citep{Springel:2009aa}. An N-body scheme that assumes spherical symmetry has also been proposed~\cite{Kamionkowski:2025fat}. More recently, the Direct Simulation Monte Carlo method~\cite{Bird1994} has been applied to SIDM halo simulations using a grid-cell approach rather than particle-based neighbor searches and kernel functions~\cite{Gurian:2025zpc}.

In this work, we develop an SIDM simulation module based on \textsc{Gadget-4} \citep{Springel2021}.\footnote{The name {SIG4} refers to our \textsc{SIdm} implementation built upon \textsc{Gadget-4}.} We design a new parallelization framework to improve the modeling of SIDM scattering while taking advantage of \textsc{Gadget-4}'s hierarchical time stepping. Our implementation builds on the cumulative-probability neighbor-sampling (CPNS) method proposed by \citep{Vogelsberger2012}, with modifications to improve the efficiency and accuracy of scattering calculations. We also implement a multiple-scattering scheme that allows multiple scattering events involving a single particle to be treated within one timestep. SIG4 supports both constant and velocity-dependent scattering cross sections.

Several numerical techniques are incorporated into SIG4 to further improve the accuracy and computational efficiency of the scattering calculations. First, we develop a custom MPI~\citep{epub8991} root-worker parallelization framework that prevents duplicate scatterings of the same particle pair and consistently identifies multiple-scattering events when particles reside on different MPI ranks. Second, we adopt the \textsc{Gadget-4} neighbor-finding algorithm to limit the number of candidate neighbors considered for each bullet particle. This substantially reduces the number of pairwise scattering evaluations compared with approaches that consider all particles within a fixed search radius (e.g.,~\cite{YangYu2022}), thereby improving computational efficiency, particularly for velocity-dependent self-interactions. Finally, we calibrate the multiple-scattering tolerance against an analytical prediction in the absence of gravity and investigate how the choice of scattering partners and the multiple-scattering tolerance affect energy conservation during the gravothermal evolution of SIDM halos. To validate SIG4, we perform controlled N-body simulations and compare our results with those from existing implementations in the literature~\cite{Tran:2025promptcusps,YangYu2022,Fischer2024}.

The rest of the paper is organized as follows. In section~\ref{numer_tech}, we discuss the algorithm and implementation of SIG4. In section \ref{results}, we test and validate the performance of SIG4 by comparing controlled N-body simulations of SIG4 against those in the literature. We also discuss the impact of the choice of the scattering partner on modeling the gravithermal evolution of SIDM halos. In section \ref{summary}, we summarize and conclude. In appendix~\ref{relation_alpha_a_b}, we show the equivalence of two options in selecting the scattering partner. Appendix~\ref{test-case-sc} presents the calibration of the neighbor search parameter and the tolerance parameter for multiple scatterings. Appendix~\ref{energy} presents tests for the relation between multiple-scattering events and the energy conservation condition.

\section{Methods}
\label{numer_tech}

In this section, we describe the algorithm used to model dark matter self-interactions in SIG4. In what follows, we introduce the methods for neighbor sampling and finding, techniques for handling multiple-scattering events, and a new parallelization framework, and implementations of velocity-dependent self-interacting cross-sections.        

\subsection{Cumulative-Probability Neighbor Sampling}
\label{scatter_method}

\begin{figure*}[ht!]
  \centering
  \includegraphics[width=1\textwidth]{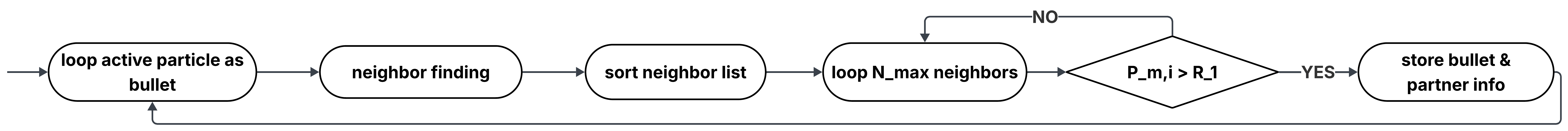}
  \caption{Illustration of the algorithm for selecting a scattering partner for each bullet (active) particle. We iterate over all active particles, construct and sort their neighbor lists, and then scan at most $N_{\max}$ neighbors, accumulating the scattering probability until the selection criterion, $P_{\mathrm{m},i} > R_1$, is met.
  }
  \label{fig:store_bullet_partner_process}
\end{figure*}

We first briefly review the CPNS method developed by \cite{Vogelsberger2012} and then present our extensions and modifications. We refer to the particle that initiates a scattering event as the bullet particle, which is selected from the set of active particles. \textsc{Gadget-4} employs a hierarchical gravity scheme \citep{Springel2021}, so the active particles are those whose kick times are synchronized with the overall simulation time.\footnote{This differs from the SIDM module implemented in \textsc{Gadget-2} by \citep{YangYu2022}, in which all particles are considered at every timestep.} The probability of a scattering event between a bullet particle and one of its neighbors is
\begin{equation}
    P_{ij} = (\sigma/m)\,m_{p}\,v_{ij}\,\Delta t_{i}\,W(r_{ij}, h_{i}),
    \label{prob_bullet_ngb}
\end{equation}
where $\sigma/m$ is the scattering cross section per unit mass, $m_p$ is the SIDM particle mass, $v_{ij}$ is the relative velocity between particles $i$ and $j$, and $\Delta t_i$ is the timestep of particle $i$. The function $W(r_{ij},h_i)$ is a cubic spline kernel adopted from the hydrodynamics module \citep{Springel2005,Vogelsberger2012,YangYu2022}, where $r_{ij}$ is the separation between particles $i$ and $j$, and $h_i$ is a smoothing length. By analogy with smoothed particle hydrodynamics, $h_i$ is determined by the following condition
\begin{equation}
    \frac{4\pi}{3}h_{i}^{3}\sum_{j:r_{ij}\leq h_{i}}\,W(r_{ij},h_{i}) = N_{\mathrm{max}} = 38,
    \label{eq:sph}
\end{equation}
where the sum runs over all particles within the smoothing length $h_i$. Defining $q_{ij}\equiv r_{ij}/h_i$, the kernel is given by
\begin{equation}
W(r_{ij},h_i)
=
\frac{8}{\pi h_i^3}
\begin{cases}
1-6q_{ij}^{2}+6q_{ij}^{3},
& 0\leq q_{ij}<\dfrac{1}{2}, \\[4pt]
2(1-q_{ij})^{3},
& \dfrac{1}{2}\leq q_{ij}<1, \\[4pt]
0,
& q_{ij}\geq1.
\end{cases}
\label{cubic_spline_kernel}
\end{equation}

We define the cumulative probability
\begin{equation}
    P_{\mathrm{m}, i} = \sum_{j=1}^{m} \frac{P_{ij}}{2},
    \label{total_prob}
\end{equation}
where the numerical factor of $1/2$ accounts for the symmetry between the two particles involved in each scattering event. A scattering event is triggered for bullet particle $i$ if there exists an integer $m\leq N_{\mathrm{max}}$ such that the cumulative probability, $P_{\mathrm{m},i}$, summed over the $m$ nearest neighbors, exceeds a uniformly distributed random number drawn independently for each bullet particle: $P_{\mathrm{m},i}>R_1$, where $R_1\in[0,1)$.

Figure~\ref{fig:store_bullet_partner_process} illustrates the algorithm for identifying scattering partners for each bullet particle. For each bullet particle, we construct a neighbor list using the neighbor-finding algorithm described in section~\ref{neighbor_finding} and sort the list by increasing distance from the bullet. We then loop over the nearest $N_{\max}$ neighbors, calculating the scattering probability between the bullet particle and each neighbor.

Once a scattering event is identified, we select a scattering neighbor. Following \cite{Vogelsberger2012}, we pick the nearest neighbor $l$ for which a second uniformly distributed random number, $R_2$, satisfies $2\times P_{\mathrm{m}, i} > R_2\in[0,1)$.
Assuming isotropic scattering, 
once the bullet particle $i$ scatters with its neighbor $j$, their velocities are updated as
\begin{equation}
    \mathbf{v}'_{i} = \mathbf{v}_{c} + 0.5\,{v}_{ij}\,\hat{\mathbf{e}}
    \quad\quad
    \mathbf{v}'_{j} = \mathbf{v}_{c} - 0.5\,{v}_{ij}\,\hat{\mathbf{e}},
\end{equation}
where ${v}_{ij}$ is the relative velocity between particles $i$ and $j$, $\mathbf{v}_{c}$ is the center-of-mass velocity and $\hat{\mathbf{e}}$ is a randomly oriented unit vector.

The CPNS method described above consists of two steps: identifying a scattering event and selecting a neighbor particle. These steps allow for different choices of probability normalization, which are equivalent up to a factor of 2. We generalize this method by introducing a parameter $\alpha$ in the neighbor-selection step, such that particle $l$ is selected as the nearest neighbor satisfying
\begin{equation}
    P_{\mathrm{l}, i}^\alpha = \sum_{j=1}^{l} \alpha P_{j} > R_2 \in [0, 1),
    \label{modCPNS-S2-totProb}
\end{equation}
where $P_{j}$ is the scattering probability between the bullet particle $i$ and a neighbor $j$, and $\alpha$ controls which neighbor is selected.

There are two possible choices for $P_j$ and $R_2$. In the first option, we set $P_j=P_{ij}$ (equation~\ref{prob_bullet_ngb}) and reuse the same random number, $R_2=R_1$. In the second option, we use a normalized probability, $P_j=P_{ij}/\left(\sum_{m=1}^{N_{\mathrm{max}}}P_{im}\right)$, and draw an independent random number, such that $R_2\ne R_1$. The two options are equivalent up to a rescaling of $\alpha$: when an independent random number is drawn, $\alpha$ increases by a factor of $2$ (see appendix~\ref{relation_alpha_a_b}). In the numerical simulations presented in section~\ref{results}, we adopt the second option, which uses independent random numbers in the two steps and thus decorrelates them. We refer to this option simply as Mod-CPNS. A larger value of $\alpha$ biases the selection toward closer neighbors, and vice versa. An important finding of this work is that the dynamics of gravothermal core collapse of simulated halos depends not only on the scattering rate but also on the choice of scattering partners.

\subsection{Neighbor Finding}
\label{neighbor_finding}

For each bullet particle, we determine the neighbor search radius, $h_{i,\mathrm{adp}}$, by imposing the following condition, analogous to equation~\ref{eq:sph},  
\begin{equation}
    \frac{4\pi}{3}h_{i, \mathrm{adp}}^{3}
    \sum_{j:r_{ij}\leq h_{i,\mathrm{adp}}}
    \,W(r_{ij},h_{i, \mathrm{adp}}) = N_{\mathrm{eff}}\,,
    \label{eq:adp}
\end{equation}
where $N_{\mathrm{eff}}$ is the effective number of neighbors \cite{Hopkins:mnras, Springel2021}, and the sum runs over all particles within $h_{i, \mathrm{adp}}$. We adopt $N_{\mathrm{eff}}=90$ and use the gravitational softening length as the initial trial value of $h_{i, \mathrm{adp}}$. We then iteratively adjust this value using equation~\ref{eq:adp} until the condition is satisfied. A particle is considered a neighbor of the $i$th bullet particle if it lies within $h_{i, \mathrm{adp}}$.

With this neighbor-finding scheme, the average number of neighbors per bullet particle, defined as the total number of neighbors divided by the total number of bullet particles at each timestep, is $N_{\mathrm{ngb}}\approx156$. This ensures that $N_{\mathrm{ngb}}\geq N_{\max}$, so that the neighbor list contains at least the maximum number of particles considered in the scattering calculation. We further validate the scheme by comparing the cumulative number of scattering events measured in SIG4 with the analytical prediction in the absence of gravity, as described in appendix~\ref{test-case-sc}. For all values of $N_{\mathrm{ngb}}$ in the range $129$--$194$, the deviations from the analytical prediction remain within approximately $1\%$ throughout the evolution. In particular, the simulation with $N_{\mathrm{ngb}}=156$ agrees with the analytical prediction to within approximately $0.5\%$.

For each bullet particle, the identified neighbors are sorted by increasing distance from the bullet, and only the nearest $N_{\max}$ particles are retained as candidate scattering partners. During the tree walk for a bullet particle on a given rank, if a relevant tree node cannot be opened locally the corresponding node and particle data are requested from the remote rank. The interrupted node is stored locally, and the tree walk resumes once the requested data have been imported.

\subsection{Multiple-Scattering}
\label{multi-scattering}

Because SIDM particles scatter through pairwise interactions, a particle may undergo multiple scatterings within a single timestep. For example, a particle may first act as a bullet particle and later be selected as the scattering partner of another bullet particle, or it may be selected as the scattering partner of multiple bullet particles. We explicitly allow for such multiple-scattering events. The extent to which they are allowed can affect the total number of scattering events. We therefore introduce a parameter to control the tolerance for multiple scatterings within each timestep.

Specifically, we introduce a multiple-scattering tolerance parameter, $T_\mu$, and compare it with a uniformly distributed random number. When a candidate multiple-scattering event is identified, the event is accepted if $T_\mu > R_3$, where $R_3\in[0,1)$ is drawn independently. Thus, $T_\mu$ controls the probability of accepting a multiple-scattering event: larger values allow a greater fraction of such events, whereas smaller values suppress multiple scatterings within a single timestep.

We use the test case described in appendix~\ref{test-case-sc} to evaluate the accuracy of the scattering implementation. In this test, we vary the multiple-scattering tolerance, $T_\mu$, and compare the cumulative number of scattering events with the analytical prediction in the absence of gravity. For all values of $T_\mu$ in the range $0$--$0.6$ considered here, the deviations from the analytical prediction remain within approximately $1\%$ over the entire evolution. In particular, the simulation with $T_\mu=0.1$ agrees with the analytical prediction to within approximately $0.5\%$. We therefore adopt $T_\mu=0.1$ as the fiducial multiple-scattering tolerance in SIG4 simulations.

We further investigate the impact of multiple scatterings on energy conservation in appendix~\ref{energy}. As expected, energy violations introduced by the scattering implementation are much smaller in gravity-free tests than in simulations with gravity. In the latter case, the impact of the multiple-scattering tolerance on energy conservation is more complex. During most of the evolution, suppressing multiple-scattering events improves energy conservation. However, this trend can reverse once the halo enters the deep core-collapse phase. A full understanding of this change in behavior requires further investigation.

\subsection{Root-Worker Parallelization Framework}
\label{root-worker framework}

\begin{figure*}[ht!]
\centering
\includegraphics[width=1\textwidth]{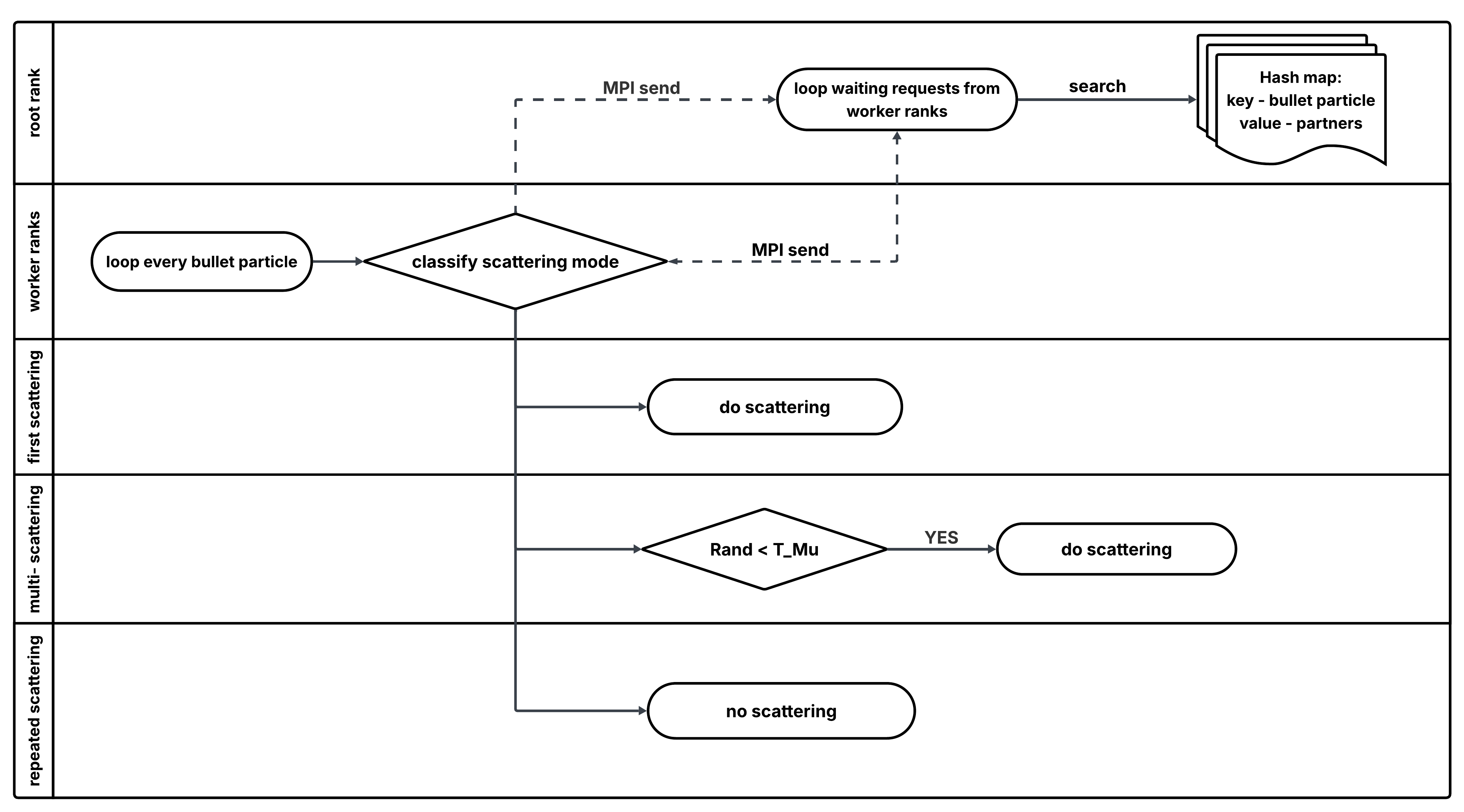}
\caption{Root-worker parallelization framework for classifying particle scattering events. All classification decisions are made by the root rank. Each worker rank iterates over its bullet particles and sends an MPI message to the root rank for each proposed bullet-partner pair. Upon receiving a request, the root rank searches its map and informs the worker rank which of the three scattering modes applies to the pair: first scattering, multiple scattering, or repeated scattering.
}
\label{frame}
\end{figure*}

\textsc{Gadget-4} is parallelized using MPI \citep{epub8991}, and thus scattering events between particles residing on different MPI ranks must be handled appropriately. We address this by designating a special rank, referred to as the root, to collect proposed scattering events and classify them. To avoid repeated scattering events and identify multiple-scattering events, we develop a new framework, illustrated in figure~\ref{frame}.

At each timestep, the neighbor list of each bullet particle is constructed on its home rank using the neighbor-finding procedure described in section~\ref{neighbor_finding}. The Mod-CPNS method is then applied locally to identify a candidate scattering partner for each bullet particle. Each worker rank sends information about its proposed bullet-partner pairs to the designated root rank via MPI communication. The root rank collects the proposed pairs from all worker ranks and maintains a global record of scattering events within the current timestep. Based on this record, it classifies each proposed interaction as a first scattering, a repeated scattering, or a multiple-scattering event. This centralized classification prevents the same particle pair from scattering repeatedly because it was independently proposed on different MPI ranks, while ensuring that multiple-scattering events are consistently identified across ranks. The classification results are then communicated back to the corresponding worker ranks via MPI. Finally, each worker rank processes the proposed interactions according to their assigned scattering types.

At each timestep, one MPI rank is designated as the root rank, while all others serve as worker ranks. The root rank maintains a complete map of bullet particles and their scattering partners, including both local and remote particles. If bullet particle $A$ and its partner $B$ are both present in the map, the pair has already scattered during the current timestep. The map is symmetric, so $A$ is also recorded as $B$'s scattering partner. After the root rank is designated, the main communication loop begins. Each worker rank sends a message to the root rank for every bullet particle to determine the type of scattering event. Each message contains the particle IDs of both the bullet and its proposed partner. The root rank then checks the map for the IDs of both particles. Three cases are possible, as discussed below.

\begin{enumerate}[label=\textbf{ \arabic*:}]
 \item If neither $A$ nor $B$ has previously scattered during the current timestep, i.e., neither particle has an entry in the map, the proposed pair $(A,B)$ is classified as a first-scattering event. The event is then recorded in the map by inserting two entries: $A$ as the key with $B$ as its value, and $B$ as the key with $A$ as its value. This symmetric representation allows the root rank to identify the pair regardless of which particle subsequently appears as the bullet particle.

\item If $A$ and $B$ have already scattered with each other during the current timestep, i.e., the map contains the entries $A\rightarrow B$ and $B\rightarrow A$, the proposed pair is classified as a repeated-scattering event. For example, suppose that both $A$ and $B$ are active particles, with $B$ selected as the scattering partner of bullet particle $A$ and $A$ selected as the scattering partner of bullet particle $B$. When the pair $(A,B)$ is processed first, the root rank classifies it as a first-scattering event and records the pair in the map. When the reversed pair $(B,A)$ is subsequently received, the root rank finds that the same two particles have already scattered and classifies it as a repeated-scattering event. This repeated event is discarded, preventing the same particle pair from scattering twice within the same timestep.

\item If $A$ has already scattered during the current timestep, but its previous scattering partner is not $B$ (or, equivalently, if $B$ has already scattered but its previous partner is not $A$), the proposed pair $(A,B)$ is classified as a multiple-scattering event. For example, suppose that $A$ previously scattered with particle $C$, so that the entries $A\rightarrow C$ and $C\rightarrow A$ have already been stored in the map. If a subsequent proposed event involves the pair $(A,B)$, the root rank recognizes that $A$ has already participated in a scattering event during this timestep and classifies $(A,B)$ as a multiple-scattering event. Whether this additional scattering is accepted is then determined by the multiple-scattering tolerance $T_{\mu}$, as described in section~\ref{multi-scattering}.
\end{enumerate}

If an event is classified as a first-scattering event, the particle pair is scattered and recorded in the map. If it is classified as a repeated-scattering event, it is discarded. If it is classified as a multiple-scattering event, further processing is carried out as described in section~\ref{multi-scattering}. If the event is accepted under the multiple-scattering prescription, the particle pair is also recorded in the map.

The map maintained by the root rank serves two main purposes. First, it is used to classify each proposed particle pair as a first-scattering, repeated-scattering, or multiple-scattering event. When a pair $(A,B)$ is classified as a first-scattering event, as in Case 1 above, the interaction is recorded by inserting two symmetric entries, $A\rightarrow B$ and $B\rightarrow A$. This allows the root rank to identify whether either particle participates in another proposed scattering later in the same timestep. Second, the map is updated whenever a multiple-scattering event is accepted. Specifically, if a proposed pair $(A,B)$ is classified as a multiple-scattering event and accepted according to the prescription described in section~\ref{multi-scattering}, the pair is likewise recorded through the entries $A\rightarrow B$ and $B\rightarrow A$. In this way, the map tracks the scattering history of the relevant particles within the current timestep, allowing subsequent proposed interactions to be classified consistently.

Our current approach, which uses a single global map maintained by one root rank, has limited scalability. In the worst case, the root rank may need to store information for every particle in the simulation. In practice, however, the total number of scattering events is much smaller than the total number of simulation particles, so the memory requirement remains manageable. If memory usage becomes a limiting factor in future simulations, the framework could be extended to use multiple root ranks, each responsible for an equal subset of particles, making use of the existing domain decomposition.

\subsection{Velocity-Dependent Cross-Sections}
\label{vel_dep_cross_section}

In addition to constant self-interaction cross sections, SIG4 supports velocity-dependent cross sections. Following \citep{YangYu2022}, we adopt the viscosity cross section, $\sigma_v$, for two benchmark models based on the Yukawa interaction in the weak-coupling Born regime~\cite{Feng:2009hw,Ibe:2009mk,Tulin:2013teo,Girmohanta:2022dog}.

\paragraph{Rutherford scattering}
\begin{equation}
\sigma_v \;=\; \frac{6\,\sigma_0\,w^{6}}{v^{6}}
\left[
\left(2+\frac{v^{2}}{w^{2}}\right)\ln\!\left(1+\frac{v^{2}}{w^{2}}\right)
- \frac{2v^{2}}{w^{2}}
\right].
\end{equation}

\paragraph{M\o{}ller scattering}
\begin{equation}
\begin{aligned}
\sigma_v \;&=\;
\frac{3\,\sigma_0\,w^{8}}{v^{8}+2v^{6}w^{2}}
\left[
2\!\left(5+5\frac{v^{2}}{w^{2}}+\frac{v^{4}}{w^{4}}\right)
\ln\!\left(1+\frac{v^{2}}{w^{2}}\right)
-5\!\left(\frac{v^{4}}{w^{4}}+2\frac{v^{2}}{w^{2}}\right)
\right].
\end{aligned}
\end{equation}
Here, $\sigma_0$ is the cross-section normalization, $w$ is the characteristic turnover velocity, and $v$ is the pairwise relative velocity. These parameters are related to the dark matter and mediator particle masses and the coupling constant \citep{YangYu2022}.

\section{Validation and Performance of SIG4}
\label{results}

In this section, we describe the validation tests and results of our simulation code.
We use \textsc{Gadget-4} combined with SIG4 to simulate the gravothermal collapse of initially Navarro-Frenk-White (NFW) density profiles \citep{Navarro1996}:
\begin{equation}
    \rho(r) = \frac{\rho_s}{{r}/{r_s} \left(1 + {r}/{r_s} \right)^2},
    \label{nfw}
\end{equation}
where $\rho_s$ and $r_s$ are scale density and scale radius, respectively. 
We compare our results with previous work using the CPNS method and analyze the effect of the scale factor $\alpha$ for both velocity-dependent and constant cross-sections. We investigate additional factors that influence halo evolution and present further details of the SIDM density evolution. Finally, we compare our results with previous work that adopts a different scattering method. Throughout this section, all simulations use the same multi-scattering tolerance $T_\mu = 0.1$. 


\subsection{Comparison with Tran et al.}

\begin{figure*}[t]
  \centering

 \includegraphics[scale=0.395]{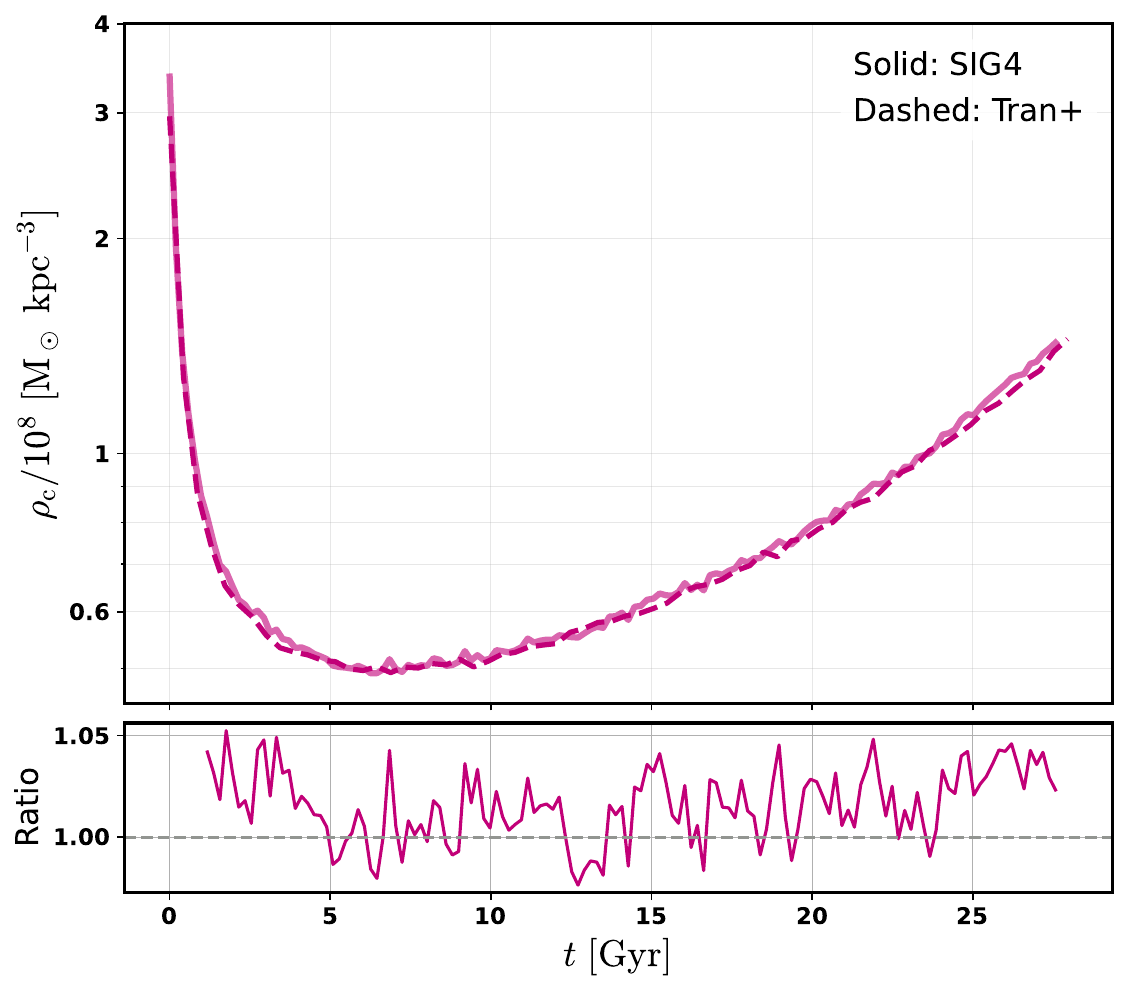}
 \includegraphics[scale=0.42]{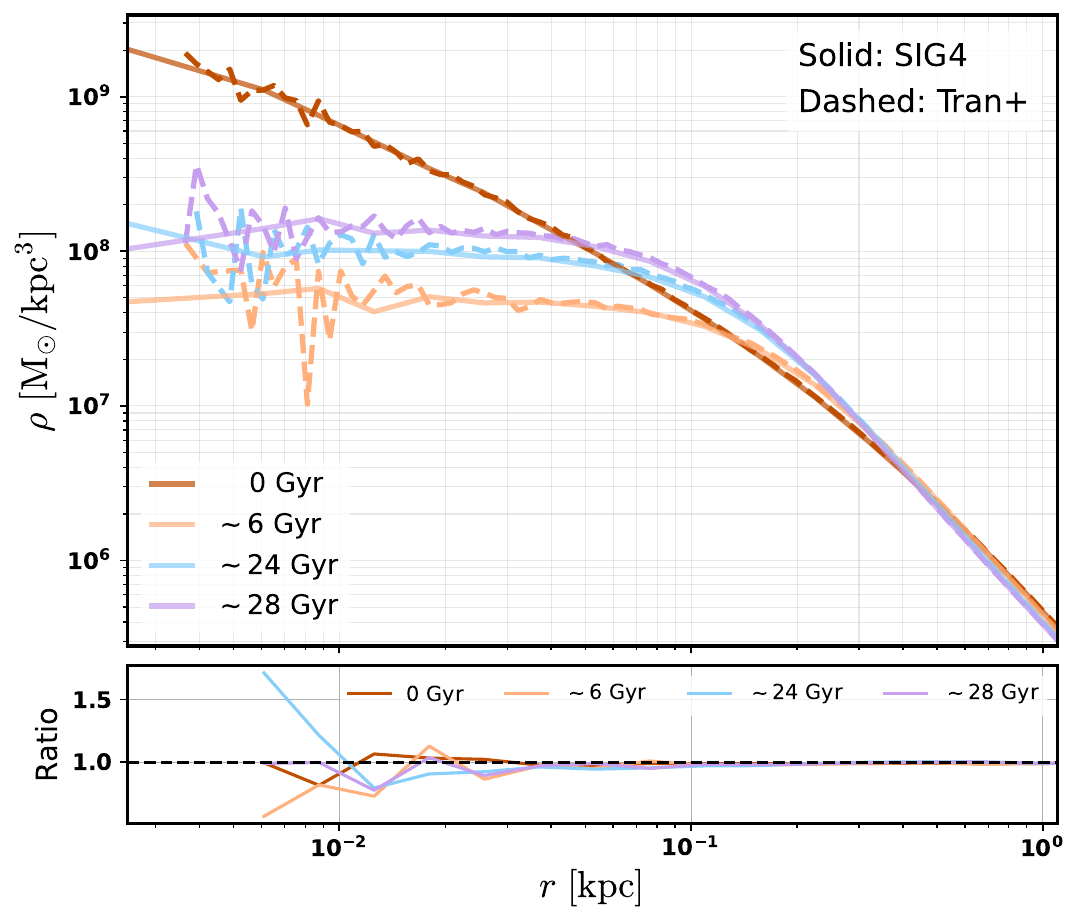}
  \caption{{\bf Left panel:} Evolution of the core density from our SIG4 simulation (solid), compared with \citep{Tran:2025promptcusps} (dashed), as well as their ratio shown in the bottom panel. {\bf Right panel:} Density profiles at four different snapshots $t=0$ (brown), $6$ (orange), $24$ (blue), and $28\,{\rm Gyr}$ (purple) from our SIG4 simulation (solid), compared with \citep{Tran:2025promptcusps} (dashed), together with their ratio shown in the bottom panel. }
  \label{comp_tran_results}
\end{figure*}

To validate SIG4, we benchmark it against the N-body SIDM simulation presented in \citep{Tran:2025promptcusps}, which employs the CPNS method for self-scattering. For a direct comparison, we set the scale factor characterizing the separation between a particle and its scattering partner to $\alpha=1$, the default value adopted in the CPNS method \citep{Vogelsberger:2012ku}. We then use SIG4 to simulate a halo with the same parameters as those in \citep{Tran:2025promptcusps}. Specifically, the total halo mass is $M_{\mathrm{halo}}=1.895\times10^{7}\,\mathrm{M_\odot}$, the scale density is $\rho_s = 1.98\times10^{7}\,\mathrm{M_\odot\,{kpc}^{-3}}$, the scale radius is $r_s = 0.352\,\mathrm{kpc}$, and the constant self-scattering cross section is $\sigma/m = 83.86\,\mathrm{cm^{2}\,g^{-1}}$. We use $N_p = 3.79\times10^{6}$ simulation particles, a kinematic timestep accuracy parameter of $\eta=1.5\times10^{-3}$, and a cell-opening accuracy parameter of $\alpha_{\rm co}=5\times10^{-3}$. The initial conditions are generated using the same code\footnote{\url{https://github.com/vinh-qtran/SoftIsoICs}}, and the simulated halo is fitted using the modified parametric density profile introduced in \citep{Tran:2025promptcusps}.

Figure~\ref{comp_tran_results} (left panel) shows the time evolution of the core density in our simulation (solid), compared with the results of \citep{Tran:2025promptcusps} (dashed), with their ratio shown in the bottom panel. The core density in our simulation is extracted using the fitting procedure described in \citep{Tran:2025promptcusps}. We find excellent agreement, with deviations of approximately $5\%$ or less throughout the entire evolution, from the core-expansion to the core-collapse phase.

Figure~\ref{comp_tran_results} (right panel) compares the density profiles from SIG4 and \citep{Tran:2025promptcusps} at four snapshots, $t=0$ (brown), $6$ (orange), $24$ (blue), and $28\,{\rm Gyr}$ (purple), with their ratio shown in the bottom panel. Again, we find excellent overall agreement. A detailed quantitative comparison at $r<10\,{\rm pc}$, however, is limited by numerical fluctuations in the density profiles reported in \citep{Tran:2025promptcusps}. These comparisons confirm that our SIDM implementation in \textsc{Gadget-4} reproduces the results of \citep{Tran:2025promptcusps}, whose SIDM implementation is based on the CPNS method introduced by \citep{Vogelsberger:2012ku} and implemented in \textsc{Arepo}~\citep{Weinberger:2019tbd}.

\subsection{The role of $\alpha$}
\label{ana_vel_dep_cross_section}

In the method described in section~\ref{scatter_method}, we introduce a scale factor $\alpha$ to characterize the seperatation distance between a bullet particle and its scattering neighbor. We investigate the impact of the chose of scattering neighbor on simulating gravothermal evolution by simulating velocity-dependent Rutherford and M\o{}ller scattering cross-sections as described in section~\ref{vel_dep_cross_section}. Such a test is important because for observationally viable SIDM models, the cross section needs to be velocity-dependent, e.g.,~\cite{Kaplinghat:2015aga,Zavala:2019sjk,Slone:2021nqd,Nadler:2023nrd}. For the initial halo parameters and simulation settings, we take their values consistent with \citep{YangYu2022}. Specifically, $M_{\mathrm{halo}} = 2.3\times10^{7}~\mathrm{M_\odot}$, $\rho_s = 2.69\times10^{8} \,\mathrm{M_\odot\,{kpc}^{-3}}$, $r_s = 0.141\,\mathrm{kpc}$, $r_{\mathrm{cutoff}} = 2.8 \,\mathrm{kpc}$. The simulation uses $N_{p} = 1\times 10^{6}$, $\eta=2.5\times10^{-3}$, $\alpha_{co}=5\times10^{-3}$, and $\epsilon = 30.8\,{\rm pc}$. For the SIDM model parameters, we take $\sigma_0/m = 2.4\times 10^4 $ cm$^2$ g$^{-1}$ and $w = 1\,\mathrm{km/s}$ \citep{YangYu2022}. The neighbor selection parameter $\alpha$ varies from $1$ to $8.5$. We note that both Rutherford and M\o{}ller simulations give rise to similar results. In what follows, we will focus on the former. 

\begin{figure*}[t]
  \centering
  \includegraphics[scale=0.33]{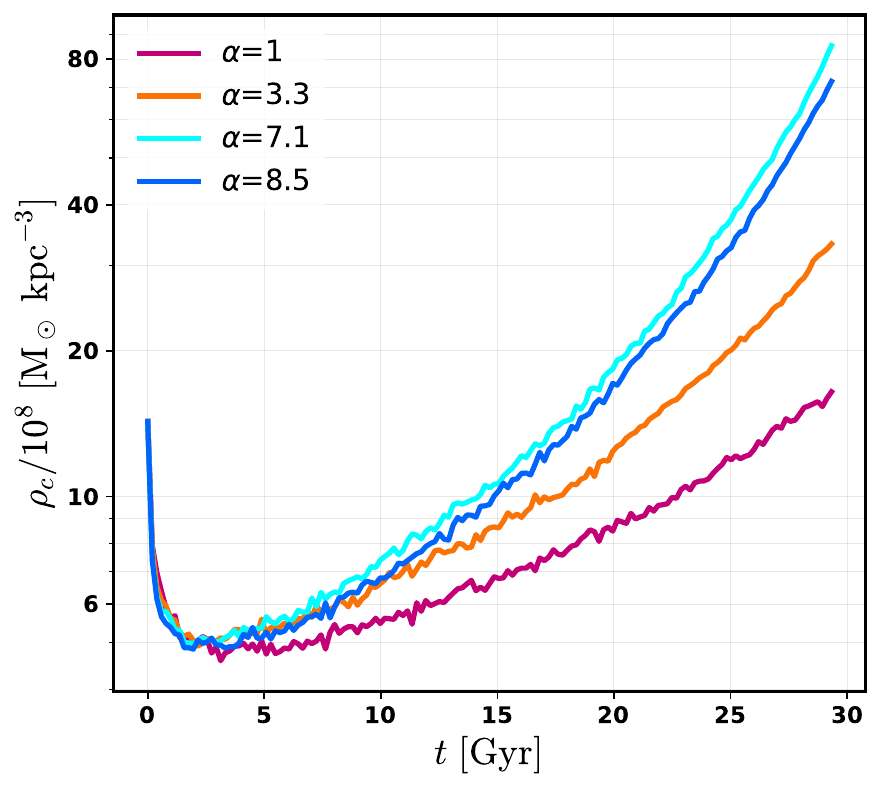}
     \includegraphics[scale=0.33]{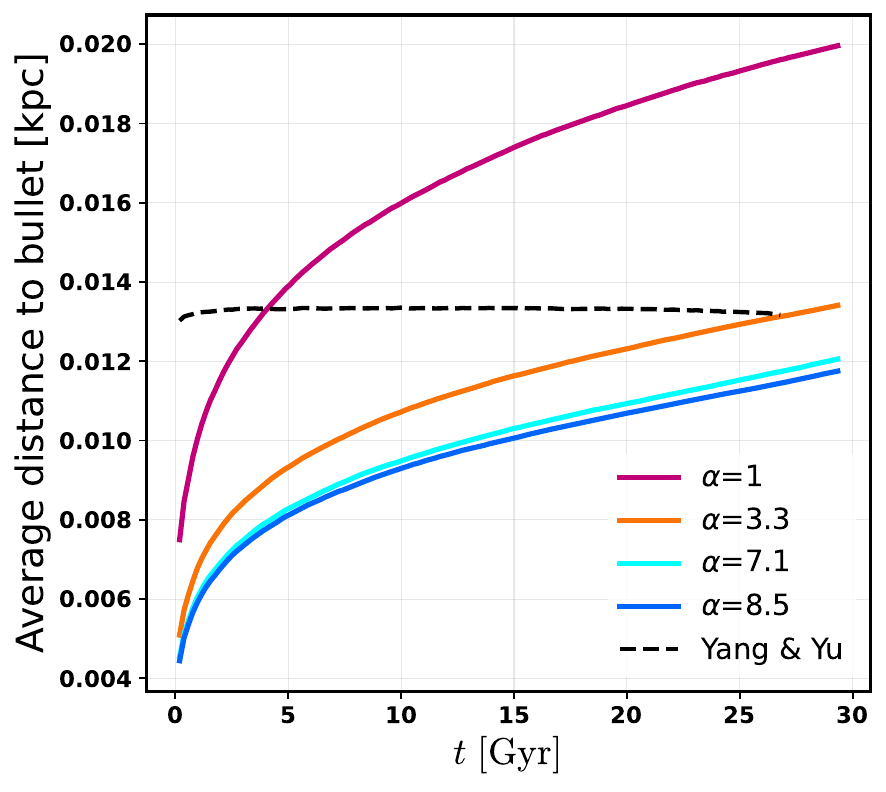}
       \includegraphics[scale=0.33]{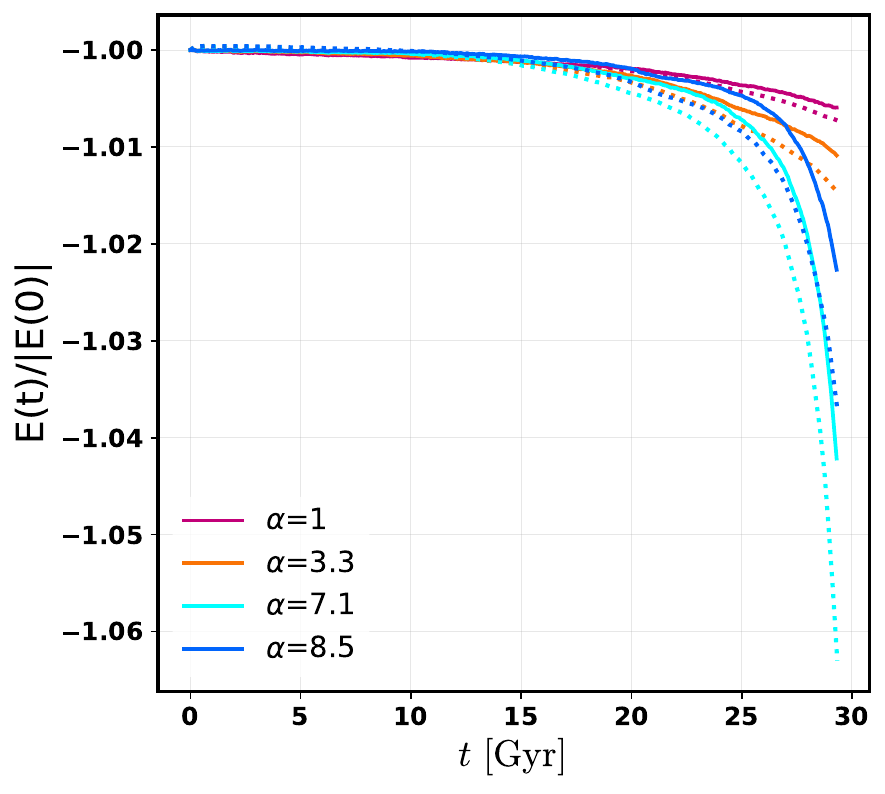}
  \caption{{\bf Left panel:} Evolution of the core density averaged within inner $30\,\mathrm{pc}$ for different values of the separation factor $\alpha=1$ (magenta), $3.3$ (orange), $7.1$ (blue), and $8.5$ (cyan). {\bf Middle panel:} Evolution of the average distance between bullet particle and its scattering pattern for the corresponding $\alpha$ values (solid). The dashed curve denotes the average distance using the method in \citep{YangYu2022}; see section~\ref{sec:yy} for details. {\bf Right panel:} Evolution of the total energy of particles normalized to the initial condition for the different $\alpha$ values. The solid curves show results obtained using the default on-the-fly calculation in \textsc{Gadget-4}, while the dotted curves are obtained using \texttt{gravitree} with the softening length effectively set to zero.}
  \label{fs_comp}
\end{figure*}

Figure~\ref{fs_comp} shows the evolution of the core density averaged within the inner $30\,\mathrm{pc}$ (left panel) and the average distance of the scattering partner to the bullet (middle panel). The inner density reaches its minimum at $t\approx3\,{\rm Gyr}$, and then increases as the halo enters the collapse phase. As $\alpha$ increases from $1$ to $8.5$, the typical scattering partner moves closer to the bullet particle, and the subsequent core collapse of the simulated halo proceeds more rapidly. However, when the selected neighbor is forced to be too close, as in the $\alpha=8.5$ case, the collapse is no longer ``accelerated" further, rather it is slightly delayed compared with the $\alpha=7.1$ case. With the range of the $\alpha$ values we consider, the inner density can be differ by a factor of $5$ at $t=30\,{\rm Gyr}$.

We note for the velocity-dependent SIDM model, changing the selected neighbor changes both the relative velocity $v_{ij}$ and the cross-section $\sigma_v/m$ through its explicit velocity dependence. Thus, the velocity-dependent factor entering the pairwise scattering probability $(\sigma_v/m)v_{ij}$, can vary with the choice of scattering partner. We have also tested the effect of $\alpha$ for a constant cross section and found a similar trend to that shown in figure~\ref{fs_comp} (left panel): a closer scattering partner (i.e., increased $\alpha$) causes a faster core collapse and then saturates. 

Figure~\ref{fs_comp} (right panel) shows the evolution of the total energy of the simulated halo, normalized to its initial value. Overall, the energy conservation condition holds reasonably well for most of the evolution history. For $t<15\,{\rm Gyr}$, the deviation is less than $0.2\%$ for all $\alpha$ values. However, as the core collapse proceeds, the deviation increases rapidly, with a rate depending on $\alpha$. At $t\approx 30\,{\rm Gyr}$, the deviation becomes $4.2\%$ for $\alpha=7.1$ and $0.6\%$ for $\alpha=1$, as shown in the solid curves. These estimates are based on the default on-the-fly calculation of particle energy using \textsc{Gadget-4}. Since it has a finite softening length, the potential energy could be less negative than it should be particularly in the deep core-collapse phase at which more particles are concentrated towards the central region of the halo. To check this, we calculate the energy using the public code \texttt{gravitree}\footnote{\url{https://github.com/phil-mansfield/gravitree}} with the softening length effectively set to zero and the results are shown in the dotted curves. Indeed, the total energy becomes more negative, with marginally greater violations of energy conservation. Nevertheless, for $t<15\,{\rm Gyr}$, the deviation is less than $0.2\%$ for all cases.  

Previous studies show that it is challenging to keep energy conservation when simulating SIDM halos in the deep collapse phase using an N-body approach~\cite{Zhong2023,Palubski_2024,Mace:2024uze,Fischer2024}. Our simulations show that the issue remains even with \textsc{Gadget-4}, a much improved gravity solver compared with previous versions of the \textsc{Gadget} code series. We have further revealed that the deviation from the energy conservation condition is correlated with the separation between bullet particle and its scattering partner, characterized by the scale factor $\alpha$. Our tests show that $\alpha=1$ yields the best energy conservation, although this may be related to the fact that the simulated halo also undergoes the slowest core collapse. Further investigation is needed to identify ways to minimize deviations from energy conservation in the deep core-collapse phase.


\subsection{Comparison with Yang \& Yu}
\label{sec:yy}

In this section, we compare SIG4 simulations of the velocity-dependent Rutherford scattering model described in section~\ref{ana_vel_dep_cross_section} with the results of \citep{YangYu2022}. The initial halo parameters and simulation settings are described in section~\ref{ana_vel_dep_cross_section} and are identical to those adopted in \citep{YangYu2022}. In~\citep{YangYu2022}, each particle searches for neighbors within a fixed spherical region and evaluates the pairwise scattering probability, $P_{ij}\propto (\sigma/m)v_{ij}W(r_{ij},h)\Delta t$, for all particles within that region. Their implementation also allows a particle to scatter with multiple neighbors during a single timestep.

Figure~\ref{closest_comp} (left panel) compares the evolution of the core density, averaged within $30\,\mathrm{pc}$, from SIG4 (solid) and \citep{YangYu2022} (dashed). For SIG4, we adopt $\alpha=3.3$, and the simulation reasonably reproduces the evolution reported in \citep{YangYu2022}. As shown in Figure~\ref{fs_comp} (right panel, orange), energy is well conserved over most of the evolution. At $t=24\,{\rm Gyr}$, the energy deviation is approximately $0.5\%$ for SIG4, compared to $1.2\%$ for the implementation of \citep{YangYu2022}. The dashed curve in figure~\ref{closest_comp} (left panel) denotes the average separation between the bullet and its scattering partner using the method in \citep{YangYu2022}. 

We have verified that, for a constant cross section, SIG4 and the SIDM implementation of \citep{YangYu2022}, which is based on \textsc{Gadget-2}, have comparable computational costs. However, for the velocity-dependent SIDM model shown in the left panel of figure~\ref{closest_comp}, SIG4 is approximately $20$ times faster than the implementation of \citep{YangYu2022}. This improvement arises mainly from two differences in the scattering implementations. First, SIG4 evaluates scattering probabilities only for particles active at the current timestep, consistent with the hierarchical time integration in \textsc{Gadget-4}, whereas \citep{YangYu2022} perform this calculation for all particles at every timestep. Our approach substantially reduces the number of probability evaluations when only a fraction of the particles are active. 

Second, SIG4 limits the number of candidate neighbors: after identifying approximately $N_{\mathrm{ngb}}$ nearby particles, it considers only the nearest $N_{\max}$ for scattering. In contrast, \citep{YangYu2022} search for all particles within a fixed radius of $h=2.8\epsilon$, where $\epsilon$ is the Plummer-equivalent softening length. As the central density increases during core collapse, the number of particles within this search region can grow substantially. By limiting the number of candidate neighbors, SIG4 reduces the computational costs of both neighbor searches and pairwise scattering calculations. This reduction is particularly beneficial for velocity-dependent scattering, which requires evaluating the relative velocity of each candidate pair. In addition, \textsc{Gadget-4} employs a more efficient gravity solver than \textsc{Gadget-2}, further contributing to the overall speedup. Together, these optimizations account for much of its improved computational efficiency.

We have also performed a simulation with a constant cross section of $\sigma/m = 80\,\mathrm{cm^2\,g^{-1}}$, following \citep{Fischer2025AccurateSIDM}. Their simulations employ an SIDM implementation~\citep{Fischer:2026lwx} in \textsc{OpenGadget3}~\citep{Dolag:2026xkw}, which models dark matter self-interactions using a kernel-overlap prescription \citep{Fischer2021}. Each dark matter particle is represented by an adaptive spline kernel, whose size is determined by a fixed number of neighboring particles. The \textsc{OpenGadget3} implementation also employs a separate timestep criterion for self-interactions and explicitly conserves energy and linear momentum. We adopt the same initial conditions as in \citep{Fischer2025AccurateSIDM} and find that SIG4, with $\alpha=7.1$, reproduces the halo evolution shown in the top panel of figure 12 of \citep{Fischer2025AccurateSIDM}. Energy conservation is also maintained well until the halo approaches the deep core-collapse phase, which occurs around $t=5\,{\rm Gyr}$. During this phase, the central density increases super-exponentially, and the energy deviation in the SIG4 simulation can reach approximately $5\%$.

\subsection{Limiting neighbor-selection schemes}

To further investigate the impact of the choice of scattering partners, we consider two limiting neighbor-selection schemes rather than varying only the distance bias through $\alpha$. In the first scheme, each bullet particle scatters with its closest neighbor. In the second, each bullet particle selects the neighbor that maximizes $(\sigma_v/m)v_{ij}$. Neither prescription includes the weighting kernel $W(r_,h_i)$; therefore, neither necessarily selects the neighbor with the highest full pairwise scattering probability.

\begin{figure}[ht!]
  \centering
   \includegraphics[scale=0.4]{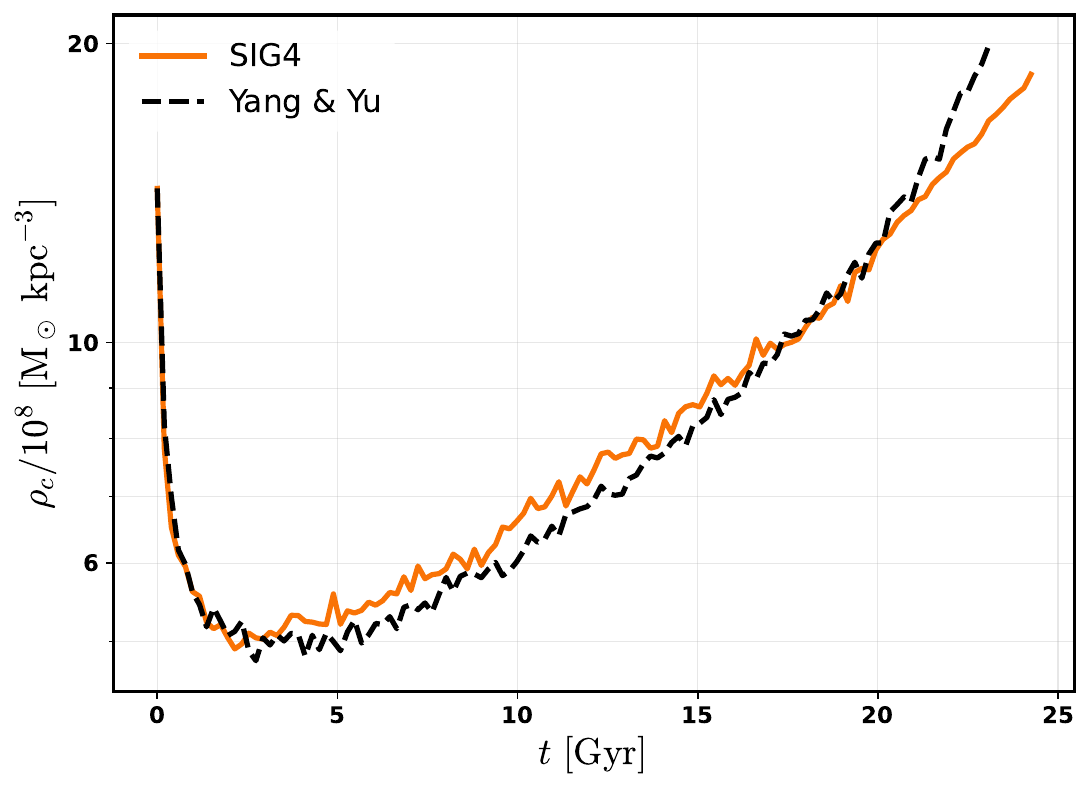}
  \includegraphics[scale=0.4]{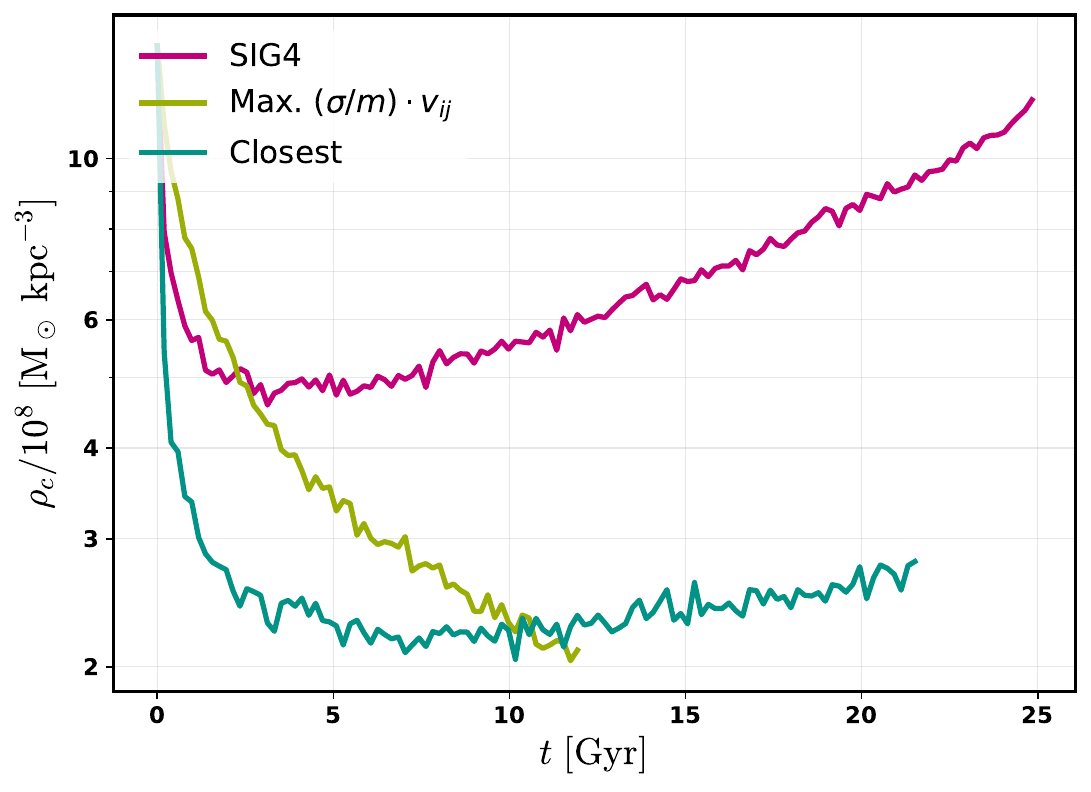}
  \caption{{\bf Left panel:} Evolution of the core density averaged within $30\,\mathrm{pc}$ for a velocity-dependent Rutherford scattering model, from our SIG4 simulation (solid), compared with that from \citep{YangYu2022} (dashed). {\bf Right panel:} Evolution of the core density averaged within $30\,\mathrm{pc}$ for different neighbor-selection schemes, including SIG4 with $\alpha=1$ (purple), the closest-neighbor selection scheme (teal), the maximum $(\sigma_v/m)\cdot v_{ij}$ selection scheme (green).}
  \label{closest_comp}
\end{figure}

Figure~\ref{closest_comp} (right panel) shows the evolution of the core density, averaged within $30\,\mathrm{pc}$ for these two neighbor-selection schemes, compared with the full SIG4 implementation with $\alpha=1$. The halo properties and simulation parameters are the same as those adopted for the simulations shown in figure~\ref{fs_comp}. For the closest-neighbor scheme, the core reaches a lower minimum density than in the full SIG4 run, and the subsequent core-collapse evolution proceeds substantially more slowly. For the maximum-$(\sigma_v/m)v_{ij}$ neighbor-selection scheme, the core density continues to decrease, and no onset of core collapse is observed within the $13\,\mathrm{Gyr}$ interval covered by the simulation.

For the closest-neighbor scheme, the scattering partner is selected solely according to spatial separation rather than according to the full pairwise scattering probability, $P_{ij}\propto (\sigma_v/m)v_{ij}W(r_{ij},h_i)$. Therefore, scattering is restricted to very local particle pairs, limiting the distance over which kinetic energy is transferred in each scattering event. This can suppress efficient conductive heat transport through the halo. The core therefore remains in the low-density, core-expansion phase for a longer time, reaches a lower minimum density, and subsequently undergoes a slower core collapse evolution. This behavior is qualitatively consistent with the dependence on the scale factor $\alpha$ shown in Figure~\ref{fs_comp}: increasing $\alpha$ initially accelerates core collapse by selecting progressively closer neighbors, but forcing the scattering partner to be too close, as in the $\alpha=8.5$ case, no longer accelerates the evolution. 

The maximum $(\sigma_v/m)v_{ij}$ scheme introduces a different selection bias. For the Rutherford scattering model adopted here, the quantity $(\sigma_v/m)v_{ij}$ reaches its maximum at a relative velocity of order the characteristic velocity scale $w$. Thus, for $w=1\,\mathrm{km\,s^{-1}}$, this prescription preferentially selects particle pairs with a small relative velocity $v_{ij}\approx1\,{\rm km/s}$, rather than selecting the pair favored by the full pairwise scattering probability. Because the velocity change and kinetic energy exchange associated with an elastic scattering event depend on the relative velocity of the pair, repeatedly selecting low-velocity pairs makes each scattering event less effective at transporting heat. In addition, this prescription does not include the spatial kernel $W(r_{ij},h_i)$, so the selected partner is not necessarily the neighbor favored by the full pairwise scattering probability. The resulting suppression of efficient conductive heat transport substantially lengthens the gravothermal evolution timescale, allowing the core density to continue decreasing and preventing the onset of core collapse as shown in figure~\ref{closest_comp}. These results indicate that it is crucial to calculate the full pairwise scattering probability in selecting the scattering partner in N-body SIDM simulations.

\section{Conclusions}
\label{summary}

In this work, we have developed and implemented an SIDM simulation module, SIG4, for \textsc{Gadget-4}. Our SIDM algorithm adopts a modified version of the cumulative-probability neighbor-sampling method. We have also developed a root-worker parallelization framework that enables the algorithm to run across multiple MPI ranks with high efficiency. In addition, we have developed a technique for stochastically accounting for multiple scattering events involving a single particle within a single timestep, allowing for a longer effective SIDM timestep without compromising accuracy. Our implementation supports both constant and velocity-dependent cross-sections. We have extensively tested the module and validated our implementation against a variety of existing simulations in the literature. We have also tested the sampling scheme against an analytic prediction in the absence of gravity (appendix~\ref{test-case-sc}).

We found that the evolution of simulated SIDM halos depends not only on the total scattering rate but also on the choice of scattering partners. To control their average separation, SIG4 introduces a scale factor $\alpha$. In general, increasing $\alpha$, which decreases the average separation, accelerates core collapse. This effect eventually saturates as the separation becomes sufficiently small, limiting further acceleration of heat conduction. By adjusting $\alpha$ while accounting for the associated energy-conservation errors, we showed that SIG4 can reproduce results from other SIDM implementations. Furthermore, tests of two limiting neighbor-selection schemes show that neither yields the correct evolution of SIDM halos, highlighting the importance of calculating the full pairwise scattering probability when selecting scattering partners in N-body SIDM simulations.

We have further investigated the interplay between the multiple-scattering scheme and energy conservation (appendix~\ref{energy}). In the absence of gravity, energy is conserved exactly when multiple scatterings are forbidden, while allowing multiple scatterings leads to only small deviations of approximately $\mathcal{O}(10^{-4})$. In simulations with gravity, energy deviations accumulate over time, and their dependence on the multiple-scattering tolerance factor $T_\mu$ is more complex. Smaller values of $T_\mu$ generally improve energy conservation during most of the evolution and can lead to higher central densities, but this trend reverses during deep core collapse. Further investigation is needed to better understand the role of multiple scatterings and their interplay with energy conservation during deep core collapse.

The SIDM module developed in this work is publicly available and can be used in a wide range of future cosmological simulations. Its high computational efficiency, combined with that of \textsc{Gadget-4}, enables efficient simulations of large cosmological volumes. For example, cosmological zoom-in simulations of velocity-dependent SIDM, such as those in the Concerto suite~\citep{Nadler:2025jwh}, which used the implementation of~\citep{YangYu2022}, can be performed more efficiently with SIG4. More broadly, efficient SIDM simulations will facilitate systematic tests of the predictions of a wide range of SIDM models across different mass scales, and SIG4 provides a powerful tool for this purpose.

\appendix
\section{The scaling relation of the scale factor}
\label{relation_alpha_a_b}

In section~\ref{scatter_method}, we discussed that there are two options to implement the Mod-CPNS algorithm. Here we show that they are equivalent up to a numerical factor. In the first step of Mod-CPNS, a bullet particle $i$ undergoes a scattering event if
\begin{equation}
  P_{\mathrm{sum}, i} = \sum_{j=1}^{N_{\mathrm{max}}} \frac{P_{ij}}{2} > R_1,
\end{equation}
where $R_1$ is uniformly distributed on $[0,1)$. Conditioned on a scattering event occurring, $R_1$ is uniformly distributed over $R_1\in\left[0, \sum_{m=1}^{N_{\mathrm{max}}} \frac{P_{im}}{2}\right)$. It is then convenient to define the rescaled random variable
\begin{equation}
  \tilde{R} \equiv \frac{2R_1}{\sum_{m=1}^{N_{\mathrm{max}}} P_{im}} \in [0,1),
  \label{appen-b-eq4}
\end{equation}
which is also uniformly distributed on $[0,1)$. In the second step of Mod-CPNS, the cumulative probability enclosed by the first $l$ neighbors is $P_{\mathrm{sum}, l} = \sum_{j=1}^{l} \alpha P_{j}$.

For Option a, we set $P_{j}=P_{ij}$ and reuse the same random number $R_1$ from the first step. The neighbor-selection criterion is therefore $P_{\mathrm{sum}, l} = \alpha_a\sum_{j=1}^{l} P_{ij} > R_1$. Multiplying both sides by $2/\left(\sum_{m=1}^{N_{\mathrm{max}}} P_{im}\right)$ gives
\begin{equation}
  2\alpha_a\frac{\sum_{j=1}^{l} P_{ij}}{\sum_{m=1}^{N_{\mathrm{max}}} P_{im}} > \tilde{R}.
  \label{appen-b-eq8}
\end{equation}

For Option b, we instead use the normalized probability
\begin{equation}
  P_{j} = \frac{P_{ij}}{\sum_{m=1}^{N_{\mathrm{max}}} P_{im}},
\end{equation}
and draw a new independent random number $R_2\in[0,1)$. The corresponding selection criterion becomes
\begin{equation}
  P_{\mathrm{sum}, l} = \alpha_b\sum_{j=1}^{l} P_{j} = \alpha_b\frac{\sum_{j=1}^{l} P_{ij}}{\sum_{m=1}^{N_{\mathrm{max}}} P_{im}} > R_2,
  \label{appen-b-eq10}
\end{equation}
Since both $\tilde{R}$ and $R_2$ are uniformly distributed on $[0,1)$, Eqs.~\ref{appen-b-eq8} and \ref{appen-b-eq10} are equivalent when $\alpha_b = 2 \alpha_a$.

\section{Calibration}
\label{test-case-sc}

In the SIG4 simulations presented in the main manuscript, the average number of neighbors per bullet particle is $N_{\rm ngb}\approx156$ from our neighbor-finding scheme and the tolerance factor for multiple scatterings is set to $T_\mu=0.1$. In this section, we describe the calibration procedure used to validate these parameters by comparing our SIDM implementation with an analytical model in the absence of gravity. This test is also performed using multiple MPI ranks, thereby providing a check of our MPI parallelization scheme.

We consider a periodic box of side length $L$, in which particles have a uniform spatial density and velocities drawn from a Maxwell–Boltzmann distribution. Under these conditions, the scattering rate can be evaluated analytically. Specifically, the total scattering rate for identical SIDM particles is

\begin{equation}
    \Gamma_{\mathrm{tot}} = \frac{1}{2} \int_{V} \frac{\rho(\mathbf{x})^{2}}{m_p^{2}} \langle \sigma v \rangle \, dV,
    \label{testEq}
\end{equation}
where $\rho(\mathbf{x})$ is the local density, $\sigma$ is the cross-section, $v$ is the relative velocity, and $m_p$ is the particle mass. Assuming a constant cross-section $\sigma$ and a 1D velocity dispersion of $\sigma_{v}^{\mathrm{MB}}$, we have $\langle \sigma v \rangle = (4/\sqrt{\pi})\,\sigma_{v}^{\mathrm{MB}}\,\sigma$. Thus, Eq. \ref{testEq} can be written as
\begin{equation}
    \Gamma_{\mathrm{tot}} = \frac{1}{2} \frac{\rho^{2}V}{m_p^{2}}\,\langle \sigma v \rangle = \frac{2}{\sqrt{\pi}} \frac{\rho^{2}V}{m_p}\,\bigg(\frac{\sigma}{m}\bigg)\,\sigma^{\mathrm{MB}}_v. 
    \label{test_sc_b2}
\end{equation}
The total number of particles is $N_{p}=\rho V/m_p$. Since the system has a uniform density and gravity is disabled, the expected cumulative number of scattering events increases linearly with time, following $N_{\rm scat}(t) = \Gamma_{\rm tot} t$.

We compare two estimates of the cumulative number of scattering events: the analytical prediction from equation~\ref{test_sc_b2} and the number measured in SIG4 simulations without gravity. For the analytical prediction, we adopt $L=10\,\mathrm{kpc}$, $\rho=1\times10^{7}\,\mathrm{M_\odot\,{kpc}^{-3}}$, $\sigma/m=10\,\mathrm{cm^{2}\,g^{-1}}$, and $\sigma_{v}^{\mathrm{MB}}=3.54\,\mathrm{km\,s^{-1}}$. For the simulations, we use the same cross section and a total of $N_{p}=1\times10^{4}$ simulation particles. We fix the separation factor to $\alpha=1$ and the maximum number of neighbors considered in the scattering calculation to $N_{\mathrm{max}}=38$. We then vary the multiple-scattering tolerance factor $T_\mu$ and the average number of neighbors per bullet particle, $N_{\rm ngb}$, by varying $N_{\mathrm{eff}}$. All simulations are performed using 16 CPU cores.

\begin{figure*}[h]
  \centering

    \includegraphics[width=0.45\textwidth]{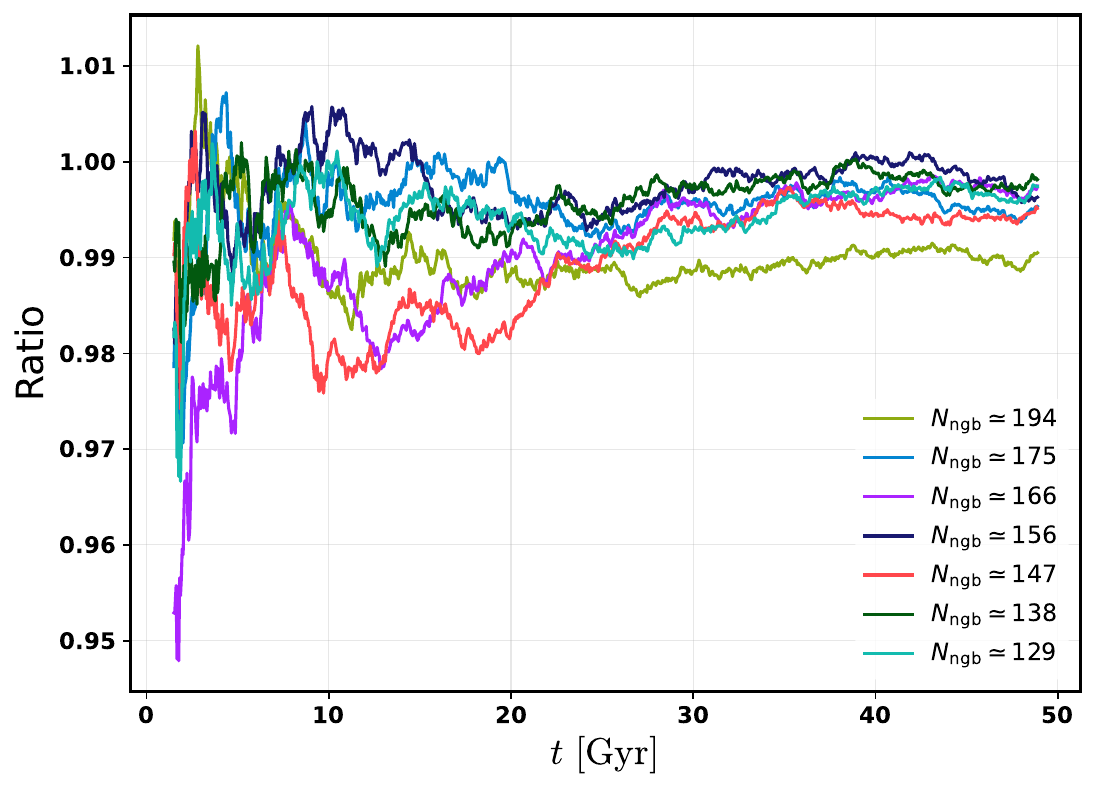}
      \includegraphics[width=0.45\textwidth]{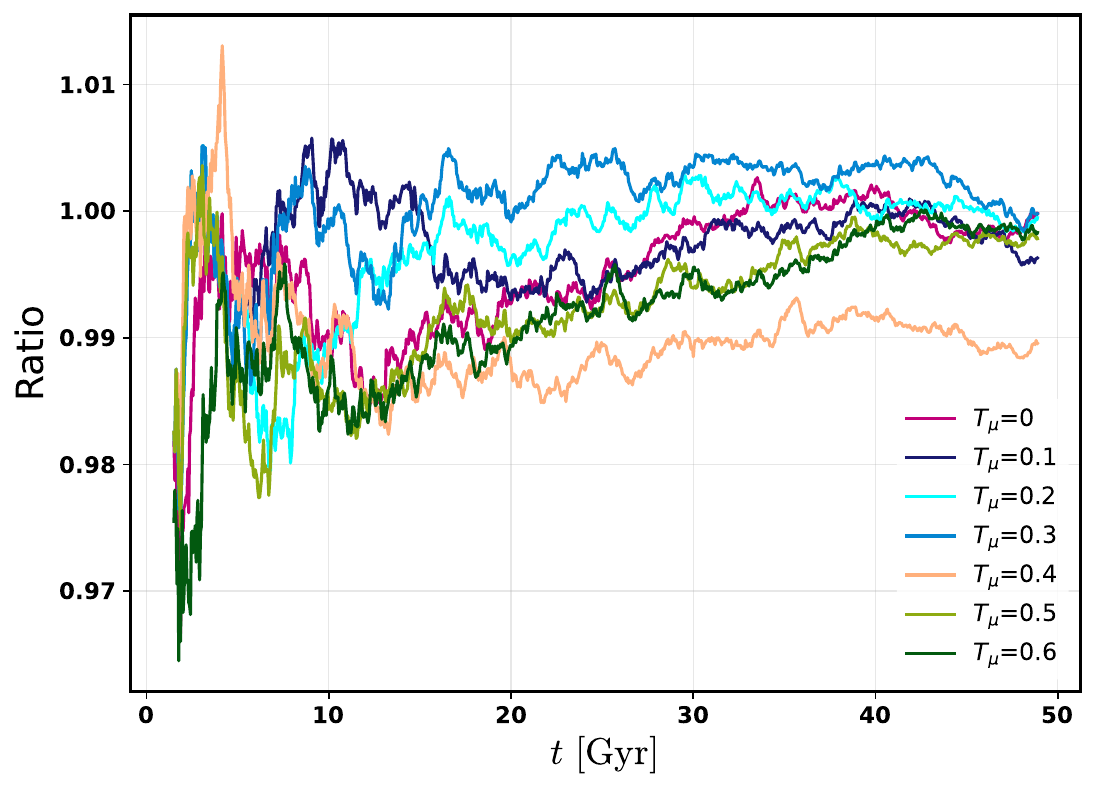}
  \caption{{\bf Left panel:} Ratio of the cumulative number of scattering events measured in the SIG4 simulation to the analytical prediction. The average number of neighbors per bullet particle, $N_{\rm ngb}$, varies from $129$ to $194$, while the multiple-scattering tolerance factor is fixed at $T_\mu=0.1$. {\bf Right panel:} Same as the left panel, but varying $T_\mu$ from $0$ to $0.6$ while fixing $N_{\rm ngb}=156$. Gravity is disabled in both simulations.
  }
  \label{testCase}
\end{figure*}

Figure~\ref{testCase} (left panel) shows the ratio of the cumulative number of scattering events measured in SIG4 to the analytical prediction, for different values of $N_{\mathrm{ngb}}$ ranging from $129$ to $194$, while fixing $T_\mu=0.1$. For all values of $N_{\mathrm{ngb}}$, the deviations from the analytical prediction remain within approximately $1\%$ over the entire $50~\mathrm{Gyr}$ evolution. In particular, for $N_{\mathrm{ngb}}=156$, the agreement is better than $0.5\%$. The neighbor-finding scheme in the SIG4 implementation gives rise to $N_{\mathrm{ngb}}\simeq156$.

Figure~\ref{testCase} (right panel) shows a similar comparison, varying the multiple-scattering tolerance parameter $T_\mu$ from $0$ to $0.6$, while fixing the average number of neighbors per bullet particle to $N_{\rm ngb}=156$. Over the entire $50~\mathrm{Gyr}$ evolution, the deviations from the analytical prediction remain within approximately $1\%$ for all values of $T_\mu$. For $T_\mu=0.1$, the agreement is better than $0.5\%$. We therefore adopt $T_\mu=0.1$ as the fiducial value in the SIG4 implementation.

\begin{figure}[ht!]
  \centering
   \includegraphics[scale=0.33]{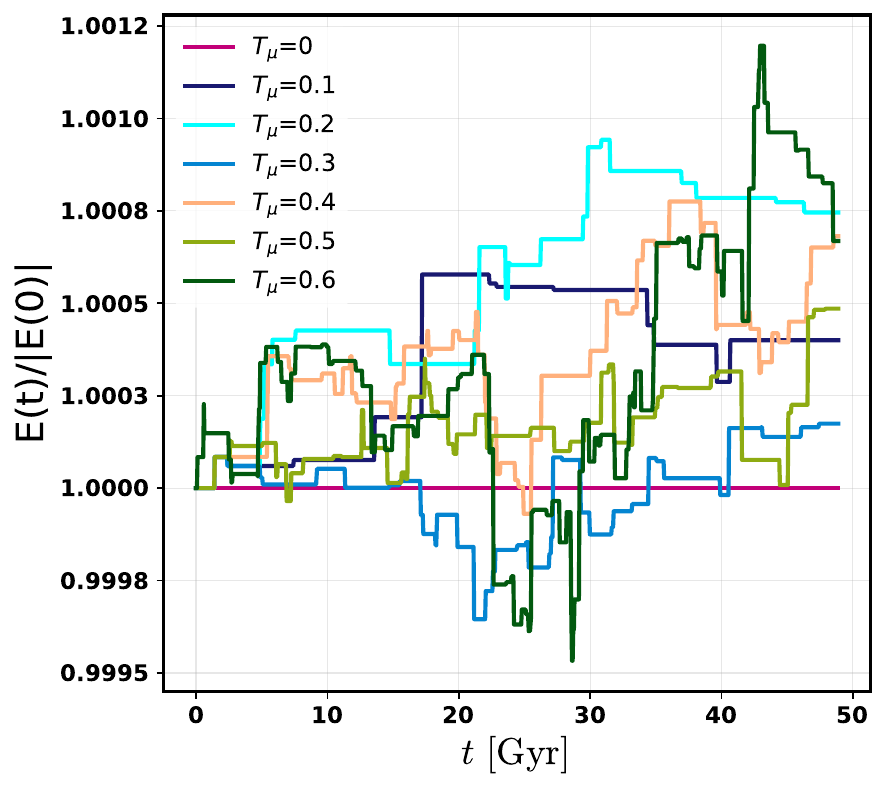}
   \includegraphics[scale=0.33]{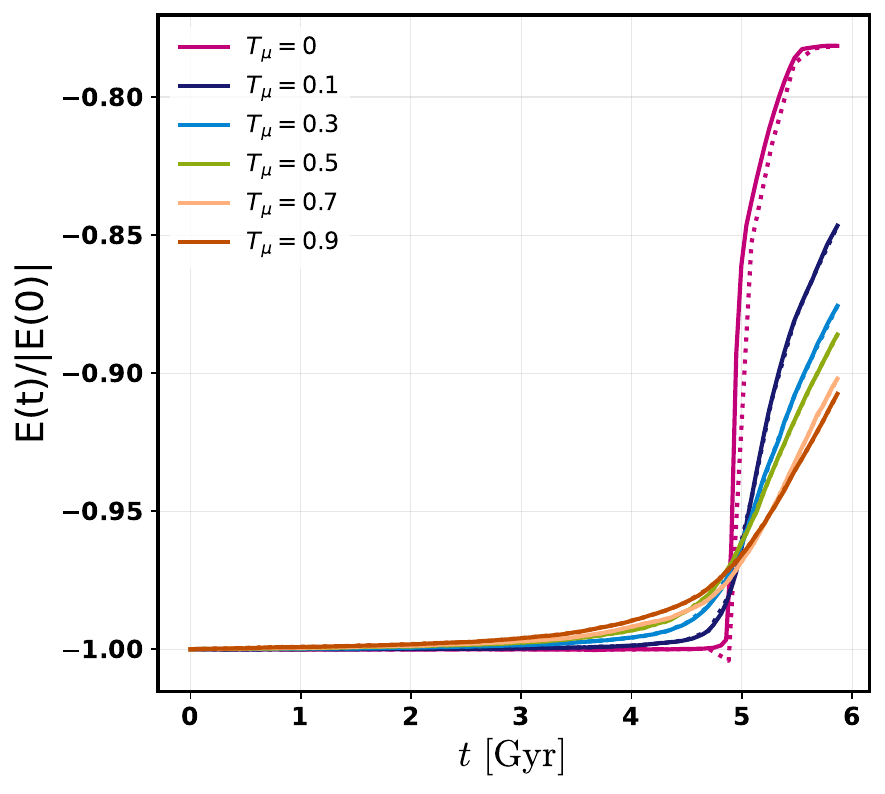}
     \includegraphics[scale=0.33]{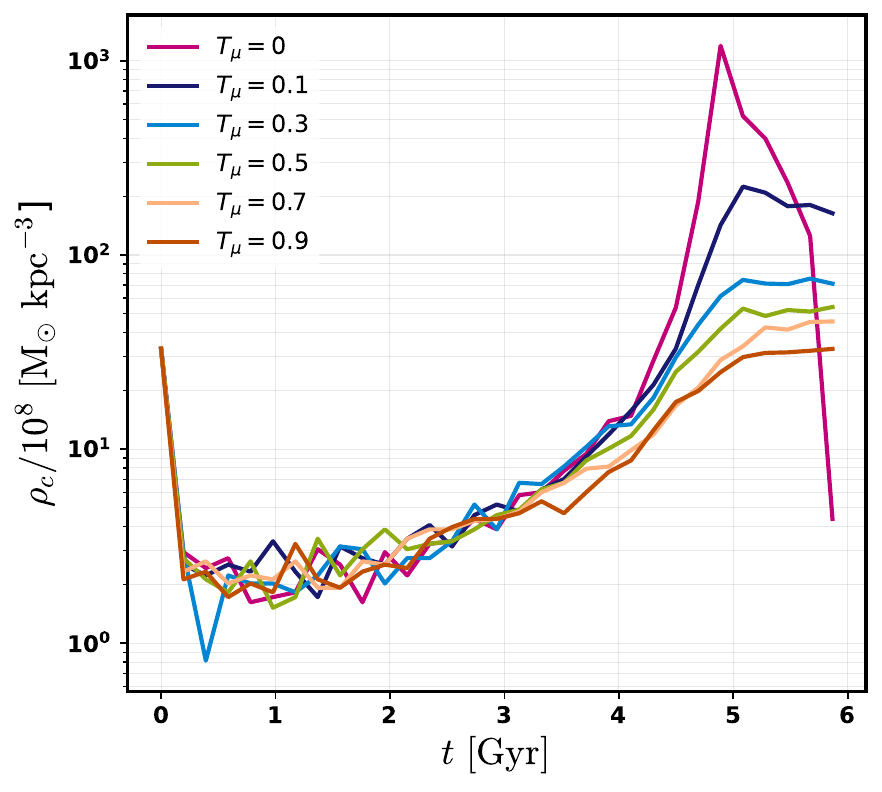}
  \caption{{\bf Left panel:} Evolution of the total energy, normalized to its initial value, for different values of $T_\mu$ in SIG4 simulations {\it without} gravity. {\bf Middle panel:} Evolution of the total energy {\it with} gravity for different values of $T_\mu$. The solid curves show results obtained using the default on-the-fly calculation in \textsc{Gadget-4}, while the dotted curves are obtained using \texttt{gravitree} with the softening length effectively set to zero. {\bf Right panel:} Evolution of the core density, averaged within $30\,{\rm pc}$. 
  }
  \label{regularRunCase}
\end{figure}

\section{More on energy conservation}
\label{energy}

We further investigate the impact of multiple scatterings on energy conservation in N-body SIDM simulations, both with and without gravity. We perform SIG4 simulations using the following halo parameters and numerical settings. The halo has a total mass of $M_{\mathrm{halo}} = 1.15\times10^{9}~\mathrm{M_\odot}$, a scale density of $\rho_s = 8.62\times10^{7} \,\mathrm{M_\odot\,{kpc}^{-3}}$, a scale radius of $r_s = 0.715\,\mathrm{kpc}$, and a cutoff radius of $r_{\mathrm{cutoff}} = 23.6 \,\mathrm{kpc}$. We assume a constant self-scattering cross section of $\sigma/m = 50~\mathrm{cm^2\,g^{-1}}$. We use $N_{p} = 1\times 10^{6}$ simulation particles, a kinematic timestep accuracy parameter of $\eta=1\times10^{-2}$, a cell-opening accuracy parameter of $\alpha_{\rm co}=5\times10^{-3}$, and a gravitational softening length of $\epsilon = 8.4$ pc. We fix $\alpha=1$, $N_{\mathrm{max}}=38$, and $N_{\mathrm{ngb}}\simeq156$, while varying $T_\mu$ from $0$ to $0.6$.

Figure~\ref{regularRunCase} (left panel) shows the evolution of the total energy, normalized to its initial value, for different values of $T_\mu$ in SIG4 simulations {\it without} gravity. For $T_\mu=0$, i.e., when multiple scatterings are completely forbidden, energy conservation is exact in the absence of gravity. When multiple scatterings are allowed, small deviations from the initial energy develop, but remain at approximately $\mathcal{O}(10^{-4})$ throughout the entire evolution of $50\,{\rm Gyr}$. We find no clear indication that larger values of $T_\mu$ lead to larger deviations.

Figure~\ref{regularRunCase} (middle panel) shows the evolution of the total energy {\it with} gravity for different values of $T_\mu$. The energy deviation accumulates over time. For $t<5\,{\rm Gyr}$, smaller tolerance factors lead to smaller energy deviations, while core collapse proceeds most slowly. However, this trend reverses for $t>5\,{\rm Gyr}$. In particular, the simulation without multiple scatterings exhibits the largest energy deviation, reaching up to $25\%$.

Figure~\ref{regularRunCase} (right panel) further shows the evolution of the core density, averaged within $30\,{\rm pc}$. Around $t\approx5\,{\rm Gyr}$, the overall trend is that simulations with smaller deviations from energy conservation have higher core densities. We also clearly see that core collapse stalls around this time. This effect is particularly pronounced for $T_\mu=0$, where artificial numerical heating is sufficiently strong to cause the halo to re-expand, leading to a subsequent decrease in the core density.

These results demonstrate that energy violations introduced by the scattering implementation are much smaller in gravity-free tests than in simulations with gravity, as expected. In the latter case, the impact of the multiple-scattering tolerance on energy conservation is more complex. During most of the evolution, suppressing multiple-scattering events tends to improve energy conservation. Surprisingly, however, this trend can reverse once the halo enters the deep core-collapse phase. A more systematic investigation is needed to understand the physical origin of this behavior, which is beyond the scope of the present study and is left for future work.

\acknowledgments

We thank Morgan Ohana for useful discussion. This work was supported by the National Science Foundation under grants AST-2435579 (H.S. and S.B.) and AST-2509639 (S.B.); the John Templeton Foundation under grants \# 63667 (S.B.) and \# 63599 (H.-B.Y.); and the U.S. Department of Energy under grant DE-SC0008541 (D.K. and H.-B.Y.). The opinions expressed in this publication are those of the authors and do not necessarily reflect the views of the funding agencies.

\bibliographystyle{JHEP}
\bibliography{references.bib}

@article{Nadler:2024kyz,
    author = "Nadler, Ethan O. and An, Rui and Yang, Daneng and Yu, Hai-Bo and Benson, Andrew and Gluscevic, Vera",
    title = "{COZMIC. III. Cosmological Zoom-in Simulations of Self-interacting Dark Matter with Suppressed Initial Conditions}",
    eprint = "2412.13065",
    archivePrefix = "arXiv",
    primaryClass = "astro-ph.CO",
    doi = "10.3847/1538-4357/adce82",
    journal = "Astrophys. J.",
    volume = "986",
    pages = "129",
    year = "2025"
}

@article{Yang:2025xsp,
    author = "Yang, Daneng and Fan, Yi-Zhong and Hou, Siyuan and Tsai, Yue-Lin Sming",
    title = "{Self-interacting dark matter with mass segregation: a unified explanation of dwarf cores and small-scale lenses}",
    eprint = "2506.14898",
    archivePrefix = "arXiv",
    primaryClass = "astro-ph.CO",
    doi = "10.1016/j.scib.2026.01.077",
    journal = "Sci. Bull.",
    volume = "71",
    pages = "1349--1356",
    year = "2026"
}

@article{Yang:2026vpq,
    author = "Yang, Meiwen and Yang, Daneng and Hou, Siyuan and Wang, Yi-Ying and Shu, Yiping and Tsai, Yue-Lin Sming",
    title = "{Baryon-Enhanced Strong Lensing Signatures of Self-Interacting Dark Matter Subhalos}",
    eprint = "2611.27249",
    archivePrefix = "arXiv",
    primaryClass = "astro-ph.CO",
    month = "11",
    year = "2026"
}

@article{Gutcke:2025dtq,
    author = "Gutcke, Thales A. and Despali, Giulia and O'Neil, Stephanie and Vogelsberger, Mark and Fattahi, Azadeh and Sanders, David B.",
    title = "{Self-interacting Dark Matter in the Center of a Local Group Dwarf Galaxy and Its Satellites}",
    eprint = "2510.05258",
    archivePrefix = "arXiv",
    primaryClass = "astro-ph.GA",
    doi = "10.3847/1538-4357/ae879a",
    journal = "Astrophys. J.",
    volume = "1007",
    number = "1",
    pages = "57",
    year = "2026"
}

@article{Despali:2025koj,
    author = "Despali, Giulia and Moscardini, Lauro and Nelson, Dylan and Pillepich, Annalisa and Springel, Volker and Vogelsberger, Mark",
    title = "{Introducing the AIDA-TNG project: Galaxy formation in alternative dark matter models}",
    eprint = "2501.12439",
    archivePrefix = "arXiv",
    primaryClass = "astro-ph.CO",
    doi = "10.1051/0004-6361/202553836",
    journal = "Astron. Astrophys.",
    volume = "697",
    pages = "A213",
    year = "2025"
}

@article{Cruz:2026wyv,
    author = "Cruz, Akaxia and Geda, Robel and Brooks, Alyson and Lisanti, Mariangela and Peter, Annika H. G. and Quinn, Thomas R. and Keller, Ben",
    title = "{Dark matter alters dwarf galaxy sizes and morphologies}",
    eprint = "2611.14638",
    archivePrefix = "arXiv",
    primaryClass = "astro-ph.CO",
    month = "11",
    year = "2026"
}

@article{Girmohanta:2022dog,
    author = "Girmohanta, Sudhakantha and Shrock, Robert",
    title = "{Cross section calculations in theories of self-interacting dark matter}",
    eprint = "2206.14395",
    archivePrefix = "arXiv",
    primaryClass = "hep-ph",
    reportNumber = "Stony Brook preprint YITP-SB-2022-23",
    doi = "10.1103/PhysRevD.106.063013",
    journal = "Phys. Rev. D",
    volume = "106",
    number = "6",
    pages = "063013",
    year = "2022"
}

@article{Fischer:2026myg,
    author = "Fischer, Moritz S.",
    title = "{Enhanced spatial resolution and performance for N-body simulation of self-interacting dark matter}",
    eprint = "2611.31364",
    archivePrefix = "arXiv",
    primaryClass = "astro-ph.CO",
    month = "11",
    year = "2026"
}

@article{Enzi:2024ygw,
    author = "Enzi, Wolfgang J. R. and Krawczyk, Coleman M. and Ballard, Daniel J. and Collett, Thomas E.",
    title = "{The overconcentrated dark halo in the strong lens SDSS J0946~+~1006 is a subhalo: evidence for self-interacting dark matter?}",
    eprint = "2411.08565",
    archivePrefix = "arXiv",
    primaryClass = "astro-ph.CO",
    doi = "10.1093/mnras/staf697",
    journal = "Mon. Not. Roy. Astron. Soc.",
    volume = "540",
    number = "1",
    pages = "247--263",
    year = "2025"
}

@article{Yu:2025tmp,
    author = "Yu, Hai-Bo",
    title = "{Core-Collapsed SIDM Halos as the Common Origin of Dense Perturbers in Lenses, Streams, and Satellites}",
    eprint = "2510.11006",
    archivePrefix = "arXiv",
    primaryClass = "astro-ph.GA",
    doi = "10.1103/txxx-97ln",
    journal = "Phys. Rev. Lett.",
    volume = "136",
    number = "14",
    pages = "141001",
    year = "2026"
}

@article{Bonaca:2018fek,
    author = "Bonaca, Ana and Hogg, David W. and Price-Whelan, Adrian M. and Conroy, Charlie",
    title = "{The Spur and the Gap in GD-1: Dynamical evidence for a dark substructure in the Milky Way halo}",
    eprint = "1811.03631",
    archivePrefix = "arXiv",
    primaryClass = "astro-ph.GA",
    doi = "10.3847/1538-4357/ab2873",
    month = "11",
    year = "2018"
}

@article{Fischer:2025rky,
    author = "Fischer, Moritz S. and Yu, Hai-Bo and Dolag, Klaus",
    title = "{Accurately simulating core-collapse self-interacting dark matter halos}",
    eprint = "2506.06269",
    archivePrefix = "arXiv",
    primaryClass = "astro-ph.CO",
    doi = "10.1051/0004-6361/202556189",
    journal = "Astron. Astrophys.",
    volume = "703",
    pages = "A234",
    year = "2025"
}

@article{Tekverk:2026slk,
    author = "Tekverk, Jonathan and Adams, Duncan K. and Birrer, Simon and Essig, Rouven and Gilman, Daniel",
    title = "{Semi-Analytic Predictions for Strong-Lensing Perturbers in Cold and Self-Interacting Dark Matter}",
    eprint = "2610.31881",
    archivePrefix = "arXiv",
    primaryClass = "astro-ph.CO",
    month = "10",
    year = "2026"
}

@article{Gilman:2026qgr,
    author = "Gilman, Daniel and Petraki, Kalliopi and Pignard, Thomas and Gurian, James and Kusenko, Alex and Nierenberg, Anna",
    title = "{Hints of self-interacting dark matter from strong gravitational lensing}",
    eprint = "2610.40766",
    archivePrefix = "arXiv",
    primaryClass = "astro-ph.CO",
    month = "10",
    year = "2026"
}

@article{vandenBosch:2026apa,
    author = "van den Bosch, Frank C. and Tokayer, Yarone M.",
    title = "{Through Ups and Downs: the Transient Lensing Behaviour of SIDM halos undergoing Core Collapse}",
    eprint = "2611.09546",
    archivePrefix = "arXiv",
    primaryClass = "astro-ph.CO",
    month = "11",
    year = "2026"
}

@article{Tajalli:2025qjx,
    author = "Tajalli, Maryam and Vegetti, Simona and O'Riordan, Conor M. and White, Simon D. M. and Fassnacht, Christopher D. and Powell, Devon M. and McKean, J. P. and Despali, Giulia",
    title = "{SHARP{\textendash}IX. The dense, low-mass perturbers in B1938+666 and J0946+1006: implications for cold and self-interacting dark matter}",
    eprint = "2505.07944",
    archivePrefix = "arXiv",
    primaryClass = "astro-ph.CO",
    doi = "10.1093/mnras/staf1357",
    journal = "Mon. Not. Roy. Astron. Soc.",
    volume = "543",
    number = "1",
    pages = "540--564",
    year = "2025"
}

@article{Vegetti:2026mmx,
    author = "Vegetti, Simona and White, Simon D. M. and McKean, John P. and Powell, Devon M. and Spingola, Cristiana and Massari, Davide and Despali, Giulia and Fassnacht, Christopher D.",
    title = "{A possible challenge for cold and warm dark matter}",
    eprint = "2601.02466",
    archivePrefix = "arXiv",
    primaryClass = "astro-ph.CO",
    doi = "10.1038/s41550-025-02746-w",
    journal = "Nature Astron.",
    volume = "10",
    number = "3",
    pages = "440--447",
    year = "2026"
}

@article{Vegetti:2009cz,
    author = "Vegetti, S. and Koopmans, L. V. E. and Bolton, A. and Treu, T. and Gavazzi, R.",
    title = "{Detection of a Dark Substructure through Gravitational Imaging}",
    eprint = "0910.0760",
    archivePrefix = "arXiv",
    primaryClass = "astro-ph.CO",
    doi = "10.1111/j.1365-2966.2010.16865.x",
    journal = "Mon. Not. Roy. Astron. Soc.",
    volume = "408",
    pages = "1969",
    year = "2010"
}

@article{Minor:2020hic,
    author = "Minor, Quinn E. and Gad-Nasr, Sophia and Kaplinghat, Manoj and Vegetti, Simona",
    title = "{An unexpected high concentration for the dark substructure in the gravitational lens SDSSJ0946+1006}",
    eprint = "2011.10627",
    archivePrefix = "arXiv",
    primaryClass = "astro-ph.GA",
    doi = "10.1093/mnras/stab2247",
    journal = "Mon. Not. Roy. Astron. Soc.",
    volume = "507",
    number = "2",
    pages = "1662--1683",
    year = "2021"
}

@article{Zhang:2026gur,
    author = "Zhang, Xingyu and Yu, Hai-Bo",
    title = "{SIDM and CDM interpretations of the million-solar-mass lensing perturber JVAS B1938+666-V}",
    eprint = "2606.12909",
    archivePrefix = "arXiv",
    primaryClass = "astro-ph.GA",
    doi = "10.1103/npqp-jgrp",
    journal = "Phys. Rev. D",
    volume = "114",
    number = "8",
    pages = "083015",
    year = "2026"
}

@book{Bird1994,
  author    = {Bird, Graeme A.},
  title     = {Molecular Gas Dynamics and the Direct Simulation of Gas Flows},
  year      = {1994},
  publisher = {Clarendon Press},
  address   = {Oxford},
  series    = {Oxford Engineering Science Series},
  number    = {42},
  isbn      = {978-0-19-856195-8}
}

@article{vandenBosch:2026iyn,
    author = "van den Bosch, Frank C. and Tokayer, Yarone M.",
    title = "{Not so Fast: Revised Calibration of SIDM Core Collapse}",
    eprint = "2610.28890",
    archivePrefix = "arXiv",
    primaryClass = "astro-ph.CO",
    month = "10",
    year = "2026"
}

@article{Kamionkowski:2025fat,
    author = "Kamionkowski, Marc and Sigurdson, Kris and Slone, Oren",
    title = "{Numerical Evolution of Self-Gravitating Halos of Self-Interacting Dark Matter}",
    eprint = "2506.04334",
    archivePrefix = "arXiv",
    primaryClass = "astro-ph.CO",
    doi = "10.1103/qht7-5tz3",
    journal = "Phys. Rev. Lett.",
    volume = "136",
    number = "20",
    pages = "201001",
    year = "2026"
}

@article{Gurian:2025zpc,
    author = "Gurian, James and May, Simon",
    title = "{Core Collapse Beyond the Fluid Approximation: The Late Evolution of Self-Interacting Dark Matter Halos}",
    eprint = "2505.15903",
    archivePrefix = "arXiv",
    primaryClass = "astro-ph.CO",
    doi = "10.1103/2ycz-3fvv",
    journal = "Phys. Rev. Lett.",
    volume = "135",
    number = "22",
    pages = "221001",
    year = "2025"
}

@article{Banerjee:2019bjp,
    author = "Banerjee, Arka and Adhikari, Susmita and Dalal, Neal and More, Surhud and Kravtsov, Andrey",
    title = "{Signatures of Self-Interacting dark matter on cluster density profile and subhalo distributions}",
    eprint = "1906.12026",
    archivePrefix = "arXiv",
    primaryClass = "astro-ph.CO",
    doi = "10.1088/1475-7516/2020/02/024",
    journal = "JCAP",
    volume = "02",
    pages = "024",
    year = "2020"
}

@article{Correa:2020qam,
    author = "Correa, Camila A.",
    title = "{Constraining velocity-dependent self-interacting dark matter with the Milky Way{\textquoteright}s dwarf spheroidal galaxies}",
    eprint = "2007.02958",
    archivePrefix = "arXiv",
    primaryClass = "astro-ph.GA",
    doi = "10.1093/mnras/stab506",
    journal = "Mon. Not. Roy. Astron. Soc.",
    volume = "503",
    number = "1",
    pages = "920--937",
    year = "2021"
}

@article{Kaplinghat:2019dhn,
    author = "Kaplinghat, Manoj and Ren, Tao and Yu, Hai-Bo",
    title = "{Dark Matter Cores and Cusps in Spiral Galaxies and their Explanations}",
    eprint = "1911.00544",
    archivePrefix = "arXiv",
    primaryClass = "astro-ph.GA",
    doi = "10.1088/1475-7516/2020/06/027",
    journal = "JCAP",
    volume = "06",
    pages = "027",
    year = "2020"
}

@article{van_den_Bosch_2026,
   title={Dynamics in the Cores of Self-Interacting Dark Matter Halos: Reduced Stalling and Accelerated Core Collapse},
   volume={9},
   ISSN={2565-6120},
   url={http://dx.doi.org/10.33232/001c.157701},
   DOI={10.33232/001c.157701},
   journal={The Open Journal of Astrophysics},
   publisher={Maynooth University},
   author={van den Bosch, Frank C. and Dattathri, Shashank},
   year={2026},
   month=Feb }

@article{Koda:2011yb,
    author = "Koda, Jun and Shapiro, Paul R.",
    title = "{Gravothermal collapse of isolated self-interacting dark matter haloes: N-body simulation versus the fluid model}",
    eprint = "1101.3097",
    archivePrefix = "arXiv",
    primaryClass = "astro-ph.CO",
    reportNumber = "TCC-001-11",
    doi = "10.1111/j.1365-2966.2011.18684.x",
    journal = "Mon. Not. Roy. Astron. Soc.",
    volume = "415",
    pages = "1125",
    year = "2011"
}

@article{Balberg:2002ue,
    author = "Balberg, Shmuel and Shapiro, Stuart L. and Inagaki, Shogo",
    title = "{Selfinteracting dark matter halos and the gravothermal catastrophe}",
    eprint = "astro-ph/0110561",
    archivePrefix = "arXiv",
    doi = "10.1086/339038",
    journal = "Astrophys. J.",
    volume = "568",
    pages = "475--487",
    year = "2002"
}

@article{Read:2018fxs,
    author = "Read, J. I. and Walker, M. G. and Steger, P.",
    title = "{Dark matter heats up in dwarf galaxies}",
    eprint = "1808.06634",
    archivePrefix = "arXiv",
    primaryClass = "astro-ph.GA",
    doi = "10.1093/mnras/sty3404",
    journal = "Mon. Not. Roy. Astron. Soc.",
    volume = "484",
    number = "1",
    pages = "1401--1420",
    year = "2019"
}

@article{DiCintio:2014xia,
    author = "Di Cintio, Arianna and Brook, Chris B. and Dutton, Aaron A. and Macci{\`o}, Andrea V. and Stinson, Greg S. and Knebe, Alexander",
    title = "{A mass-dependent density profile for dark matter haloes including the influence of galaxy formation}",
    eprint = "1404.5959",
    archivePrefix = "arXiv",
    primaryClass = "astro-ph.CO",
    doi = "10.1093/mnras/stu729",
    journal = "Mon. Not. Roy. Astron. Soc.",
    volume = "441",
    number = "4",
    pages = "2986--2995",
    year = "2014"
}

@article{Lazar:2020pjs,
    author = "Lazar, Alexandres and others",
    title = "{A dark matter profile to model diverse feedback-induced core sizes of $\Lambda$CDM haloes}",
    eprint = "2004.10817",
    archivePrefix = "arXiv",
    primaryClass = "astro-ph.GA",
    doi = "10.1093/mnras/staa2101",
    journal = "Mon. Not. Roy. Astron. Soc.",
    volume = "497",
    number = "2",
    pages = "2393--2417",
    year = "2020"
}

@article{Governato:2009bg,
    author = "Governato, Fabio and others",
    title = "{At the heart of the matter: the origin of bulgeless dwarf galaxies and Dark Matter cores}",
    eprint = "0911.2237",
    archivePrefix = "arXiv",
    primaryClass = "astro-ph.CO",
    doi = "10.1038/nature08640",
    journal = "Nature",
    volume = "463",
    pages = "203--206",
    year = "2010"
}

@article{Cruz:2025wfz,
    author = "Cruz, Akaxia and Brooks, Alyson M. and Lisanti, Mariangela and Peter, Annika H. G. and Geda, Robel and Quinn, Thomas and Tremmel, Michael and Munshi, Ferah and Keller, Ben and Wadsley, James",
    title = "{Galaxy Size and Rotation Curve Diversity in {\ensuremath{\Lambda}}CDM with Baryons}",
    eprint = "2510.11800",
    archivePrefix = "arXiv",
    primaryClass = "astro-ph.GA",
    doi = "10.3847/1538-4357/ae69ce",
    journal = "Astrophys. J.",
    volume = "1005",
    number = "2",
    pages = "157",
    year = "2026"
}

@article{Yang:2022mxl,
    author = "Yang, Daneng and Nadler, Ethan O. and Yu, Hai-Bo",
    title = "{Strong Dark Matter Self-interactions Diversify Halo Populations within and surrounding the Milky Way}",
    eprint = "2211.13768",
    archivePrefix = "arXiv",
    primaryClass = "astro-ph.GA",
    doi = "10.3847/1538-4357/acc73e",
    journal = "Astrophys. J.",
    volume = "949",
    number = "2",
    pages = "67",
    year = "2023"
}

@article{Turner:2020vlf,
    author = "Turner, Hannah C. and Lovell, Mark R. and Zavala, Jes{\'u}s and Vogelsberger, Mark",
    title = "{The onset of gravothermal core collapse in velocity-dependent self-interacting dark matter subhaloes}",
    eprint = "2010.02924",
    archivePrefix = "arXiv",
    primaryClass = "astro-ph.GA",
    doi = "10.1093/mnras/stab1725",
    journal = "Mon. Not. Roy. Astron. Soc.",
    volume = "505",
    number = "4",
    pages = "5327--5339",
    year = "2021"
}

@article{Fischer:2023lvl,
    author = {Fischer, Moritz S. and Kasselmann, Lenard and Br{\"u}ggen, Marcus and Dolag, Klaus and Kahlhoefer, Felix and Ragagnin, Antonio and Robertson, Andrew and Schmidt-Hoberg, Kai},
    title = "{Cosmological and idealized simulations of dark matter haloes with velocity-dependent, rare and frequent self-interactions}",
    eprint = "2310.07750",
    archivePrefix = "arXiv",
    primaryClass = "astro-ph.CO",
    doi = "10.1093/mnras/stae699",
    journal = "Mon. Not. Roy. Astron. Soc.",
    volume = "529",
    number = "3",
    pages = "2327--2348",
    year = "2024"
}

@article{Correa:2022dey,
    author = "Correa, Camila A. and Schaller, Matthieu and Ploeckinger, Sylvia and Anau Montel, Noemi and Weniger, Christoph and Ando, Shin{\textquoteright}ichiro",
    title = "{TangoSIDM: tantalizing models of self-interacting dark matter}",
    eprint = "2206.11298",
    archivePrefix = "arXiv",
    primaryClass = "astro-ph.GA",
    doi = "10.1093/mnras/stac2830",
    journal = "Mon. Not. Roy. Astron. Soc.",
    volume = "517",
    number = "2",
    pages = "3045--3063",
    year = "2022"
}

@article{Nadler:2025jwh,
    author = "Nadler, Ethan O. and Kong, Demao and Yang, Daneng and Yu, Hai-Bo",
    title = "{SIDM Concerto: Compilation and Data Release of Self-interacting Dark Matter Zoom-in Simulations}",
    eprint = "2503.10748",
    archivePrefix = "arXiv",
    primaryClass = "astro-ph.CO",
    doi = "10.3847/1538-4357/adf553",
    journal = "Astrophys. J.",
    volume = "991",
    number = "1",
    pages = "69",
    year = "2025"
}

@article{ManceraPina:2024ybj,
    author = "Mancera Pi{\~n}a, Pavel E. and Golini, Giulia and Trujillo, Ignacio and Montes, Mireia",
    title = "{Exploring the nature of dark matter with the extreme galaxy AGC 114905}",
    eprint = "2404.06537",
    archivePrefix = "arXiv",
    primaryClass = "astro-ph.GA",
    doi = "10.1051/0004-6361/202450230",
    journal = "Astron. Astrophys.",
    volume = "689",
    pages = "A344",
    year = "2024"
}

@article{ManceraPina:2026rmn,
    author = "Mancera Pi{\~n}a, Pavel E. and Read, Justin I. and Sarrato-Al{\'o}s, Jorge and Muni, Claudia",
    title = "{Dark matter haloes from dwarf to massive galaxies: no systematic inner-density tension with {\ensuremath{\Lambda}}CDM hydrodynamical simulations}",
    eprint = "2609.25220",
    archivePrefix = "arXiv",
    primaryClass = "astro-ph.GA",
    doi = "10.1051/0004-6361/202662621",
    month = "9",
    year = "2026"
}

@article{Ohana:2026bwl,
    author = "Ohana, Morgan and Zhang, Xingyu and Yu, Hai-Bo",
    title = "{Cold dark matter and self-interacting dark matter interpretations of cloud-9}",
    eprint = "2608.04362",
    archivePrefix = "arXiv",
    primaryClass = "astro-ph.GA",
    doi = "10.1016/j.dark.2026.102452",
    journal = "Phys. Dark Univ.",
    volume = "54",
    pages = "102452",
    year = "2026"
}

@article{Nadler:2023nrd,
    author = "Nadler, Ethan O. and Yang, Daneng and Yu, Hai-Bo",
    title = "{A Self-interacting Dark Matter Solution to the Extreme Diversity of Low-mass Halo Properties}",
    eprint = "2306.01830",
    archivePrefix = "arXiv",
    primaryClass = "astro-ph.GA",
    doi = "10.3847/2041-8213/ad0e09",
    journal = "Astrophys. J. Lett.",
    volume = "958",
    number = "2",
    pages = "L39",
    year = "2023"
}

@article{Zhang:2024ggu,
    author = "Zhang, Xingyu and Yu, Hai-Bo and Yang, Daneng and An, Haipeng",
    title = "{Self-interacting Dark Matter Interpretation of Crater II}",
    eprint = "2401.04985",
    archivePrefix = "arXiv",
    primaryClass = "astro-ph.GA",
    doi = "10.3847/2041-8213/ad50cd",
    journal = "Astrophys. J. Lett.",
    volume = "968",
    number = "1",
    pages = "L13",
    year = "2024"
}

@article{Kong:2026piq,
    author = "Kong, Demao and Yu, Hai-Bo",
    title = "{Gravothermal Collapse: Robust Against Baryonic Feedback}",
    eprint = "2605.31335",
    archivePrefix = "arXiv",
    primaryClass = "astro-ph.CO",
    month = "5",
    year = "2026"
}

@article{Kong:2025irr,
    author = "Kong, Demao and Yu, Hai-Bo",
    title = "{Probing signals of self-interacting dark matter core collapse in Hi-rich galaxies}",
    eprint = "2501.06413",
    archivePrefix = "arXiv",
    primaryClass = "astro-ph.GA",
    doi = "10.1016/j.dark.2025.101939",
    journal = "Phys. Dark Univ.",
    volume = "48",
    pages = "101939",
    year = "2025"
}

@article{Kong:2025sqx,
    author = "Kong, Demao and Nadler, Ethan O. and Yu, Hai-Bo",
    title = "{Strong-lensing perturber signatures in self-interacting dark matter simulations}",
    eprint = "2510.01491",
    archivePrefix = "arXiv",
    primaryClass = "astro-ph.CO",
    doi = "10.1103/xrqk-1w95",
    journal = "Phys. Rev. D",
    volume = "114",
    number = "4",
    pages = "043011",
    year = "2026"
}

@article{Roberts:2024uyw,
    author = "Roberts, M. Grant and Kaplinghat, Manoj and Valli, Mauro and Yu, Hai-Bo",
    title = "{Gravothermal collapse and the diversity of galactic rotation curves}",
    eprint = "2407.15005",
    archivePrefix = "arXiv",
    primaryClass = "astro-ph.GA",
    doi = "10.1103/PhysRevD.111.103041",
    journal = "Phys. Rev. D",
    volume = "111",
    number = "10",
    pages = "103041",
    year = "2025"
}

@article{Zhang:2024fib,
    author = "Zhang, Xingyu and Yu, Hai-Bo and Yang, Daneng and Nadler, Ethan O.",
    title = "{The GD-1 Stellar Stream Perturber as a Core-collapsed Self-interacting Dark Matter Halo}",
    eprint = "2409.19493",
    archivePrefix = "arXiv",
    primaryClass = "astro-ph.GA",
    doi = "10.3847/2041-8213/ada02b",
    journal = "Astrophys. J. Lett.",
    volume = "978",
    number = "2",
    pages = "L23",
    year = "2025"
}

@article{Fischer:2026ryr,
    author = "Fischer, Moritz S. and Yu, Hai-Bo",
    title = "{The dark fate of ultra-faint dwarfs: Gravothermal collapse in action}",
    eprint = "2603.04508",
    archivePrefix = "arXiv",
    primaryClass = "astro-ph.CO",
    doi = "10.1051/0004-6361/202659748",
    journal = "Astron. Astrophys.",
    volume = "711",
    pages = "A68",
    year = "2026"
}

@article{Kaplinghat:2013xca,
    author = "Kaplinghat, Manoj and Keeley, Ryan E. and Linden, Tim and Yu, Hai-Bo",
    title = "{Tying Dark Matter to Baryons with Self-interactions}",
    eprint = "1311.6524",
    archivePrefix = "arXiv",
    primaryClass = "astro-ph.CO",
    doi = "10.1103/PhysRevLett.113.021302",
    journal = "Phys. Rev. Lett.",
    volume = "113",
    pages = "021302",
    year = "2014"
}

@article{Creasey:2017qxc,
    author = "Creasey, Peter and Sameie, Omid and Sales, Laura V. and Yu, Hai-Bo and Vogelsberger, Mark and Zavala, Jes{\'u}s",
    title = "{Spreading out and staying sharp {\textendash} creating diverse rotation curves via baryonic and self-interaction effects}",
    eprint = "1612.03903",
    archivePrefix = "arXiv",
    primaryClass = "astro-ph.GA",
    doi = "10.1093/mnras/stx522",
    journal = "Mon. Not. Roy. Astron. Soc.",
    volume = "468",
    number = "2",
    pages = "2283--2295",
    year = "2017"
}

@article{Zentner:2022xux,
    author = "Zentner, Aidan and Dandavate, Siddharth and Slone, Oren and Lisanti, Mariangela",
    title = "{A critical assessment of solutions to the galaxy diversity problem}",
    eprint = "2202.00012",
    archivePrefix = "arXiv",
    primaryClass = "astro-ph.GA",
    doi = "10.1088/1475-7516/2022/07/031",
    journal = "JCAP",
    volume = "07",
    number = "07",
    pages = "031",
    year = "2022"
}

@article{Jia:2026ocr,
    author = "Jia, Zixiang and Jiang, Fangzhou and Li, Shubo and Li, Ran and Wang, Jing and Zhu, Ling",
    title = "{An enhanced isothermal jeans approach to constraining dark matter self-interactions from galactic kinematics}",
    eprint = "2601.17118",
    archivePrefix = "arXiv",
    primaryClass = "astro-ph.GA",
    doi = "10.1093/mnras/stag969",
    journal = "Mon. Not. Roy. Astron. Soc.",
    volume = "549",
    number = "3",
    pages = "stag969",
    year = "2026"
}

@article{Ren:2018jpt,
    author = "Ren, Tao and Kwa, Anna and Kaplinghat, Manoj and Yu, Hai-Bo",
    title = "{Reconciling the Diversity and Uniformity of Galactic Rotation Curves with Self-Interacting Dark Matter}",
    eprint = "1808.05695",
    archivePrefix = "arXiv",
    primaryClass = "astro-ph.GA",
    doi = "10.1103/PhysRevX.9.031020",
    journal = "Phys. Rev. X",
    volume = "9",
    number = "3",
    pages = "031020",
    year = "2019"
}

@article{Kamada:2016euw,
    author = "Kamada, Ayuki and Kaplinghat, Manoj and Pace, Andrew B. and Yu, Hai-Bo",
    title = "{How the Self-Interacting Dark Matter Model Explains the Diverse Galactic Rotation Curves}",
    eprint = "1611.02716",
    archivePrefix = "arXiv",
    primaryClass = "astro-ph.GA",
    doi = "10.1103/PhysRevLett.119.111102",
    journal = "Phys. Rev. Lett.",
    volume = "119",
    number = "11",
    pages = "111102",
    year = "2017"
}

@article{Tulin:2013teo,
    author = "Tulin, Sean and Yu, Hai-Bo and Zurek, Kathryn M.",
    title = "{Beyond Collisionless Dark Matter: Particle Physics Dynamics for Dark Matter Halo Structure}",
    eprint = "1302.3898",
    archivePrefix = "arXiv",
    primaryClass = "hep-ph",
    doi = "10.1103/PhysRevD.87.115007",
    journal = "Phys. Rev. D",
    volume = "87",
    number = "11",
    pages = "115007",
    year = "2013"
}

@article{Feng:2009hw,
    author = "Feng, Jonathan L. and Kaplinghat, Manoj and Yu, Hai-Bo",
    title = "{Halo Shape and Relic Density Exclusions of Sommerfeld-Enhanced Dark Matter Explanations of Cosmic Ray Excesses}",
    eprint = "0911.0422",
    archivePrefix = "arXiv",
    primaryClass = "hep-ph",
    reportNumber = "UCI-TR-2009-12",
    doi = "10.1103/PhysRevLett.104.151301",
    journal = "Phys. Rev. Lett.",
    volume = "104",
    pages = "151301",
    year = "2010"
}

@article{Zeng:2021ldo,
    author = "Zeng, Zhichao Carton and Peter, Annika H. G. and Du, Xiaolong and Benson, Andrew and Kim, Stacy and Jiang, Fangzhou and Cyr-Racine, Francis-Yan and Vogelsberger, Mark",
    title = "{Core-collapse, evaporation, and tidal effects: the life story of a self-interacting dark matter subhalo}",
    eprint = "2110.00259",
    archivePrefix = "arXiv",
    primaryClass = "astro-ph.CO",
    doi = "10.1093/mnras/stac1094",
    journal = "Mon. Not. Roy. Astron. Soc.",
    volume = "513",
    number = "4",
    pages = "4845--4868",
    year = "2022"
}

@article{Sameie:2019zfo,
    author = "Sameie, Omid and Yu, Hai-Bo and Sales, Laura V. and Vogelsberger, Mark and Zavala, Jes{\'u}s",
    title = "{Self-Interacting Dark Matter Subhalos in the Milky Way{\textquoteright}s Tides}",
    eprint = "1904.07872",
    archivePrefix = "arXiv",
    primaryClass = "astro-ph.GA",
    doi = "10.1103/PhysRevLett.124.141102",
    journal = "Phys. Rev. Lett.",
    volume = "124",
    number = "14",
    pages = "141102",
    year = "2020"
}

@article{Nishikawa:2019lsc,
    author = "Nishikawa, Hiroya and Boddy, Kimberly K. and Kaplinghat, Manoj",
    title = "{Accelerated core collapse in tidally stripped self-interacting dark matter halos}",
    eprint = "1901.00499",
    archivePrefix = "arXiv",
    primaryClass = "astro-ph.GA",
    doi = "10.1103/PhysRevD.101.063009",
    journal = "Phys. Rev. D",
    volume = "101",
    number = "6",
    pages = "063009",
    year = "2020"
}

@article{Essig:2018pzq,
    author = "Essig, Rouven and Mcdermott, Samuel D. and Yu, Hai-Bo and Zhong, Yi-Ming",
    title = "{Constraining Dissipative Dark Matter Self-Interactions}",
    eprint = "1809.01144",
    archivePrefix = "arXiv",
    primaryClass = "hep-ph",
    reportNumber = "FERMILAB-PUB-18-437-A",
    doi = "10.1103/PhysRevLett.123.121102",
    journal = "Phys. Rev. Lett.",
    volume = "123",
    number = "12",
    pages = "121102",
    year = "2019"
}

@article{KuziodeNaray:2009oon,
    author = "Kuzio de Naray, Rachel and Martinez, Gregory D. and Bullock, James S. and Kaplinghat, Manoj",
    title = "{The Case Against Warm or Self-Interacting Dark Matter as Explanations for Cores in Low Surface Brightness Galaxies}",
    eprint = "0912.3518",
    archivePrefix = "arXiv",
    primaryClass = "astro-ph.CO",
    doi = "10.1088/2041-8205/710/2/L161",
    journal = "Astrophys. J. Lett.",
    volume = "710",
    pages = "L161",
    year = "2010"
}

@article{Oman:2015xda,
    author = "Oman, Kyle A. and others",
    title = "{The unexpected diversity of dwarf galaxy rotation curves}",
    eprint = "1504.01437",
    archivePrefix = "arXiv",
    primaryClass = "astro-ph.GA",
    doi = "10.1093/mnras/stv1504",
    journal = "Mon. Not. Roy. Astron. Soc.",
    volume = "452",
    number = "4",
    pages = "3650--3665",
    year = "2015"
}

@article{Pillepich:2017jle,
    author = "Pillepich, Annalisa and others",
    title = "{Simulating Galaxy Formation with the IllustrisTNG Model}",
    eprint = "1703.02970",
    archivePrefix = "arXiv",
    primaryClass = "astro-ph.GA",
    doi = "10.1093/mnras/stx2656",
    journal = "Mon. Not. Roy. Astron. Soc.",
    volume = "473",
    number = "3",
    pages = "4077--4106",
    year = "2018"
}

@article{Hopkins:2013vha,
    author = "Hopkins, Philip F. and Keres, Dusan and Onorbe, Jose and Faucher-Giguere, Claude-Andre and Quataert, Eliot and Murray, Norm and Bullock, James S.",
    title = "{Galaxies on FIRE (Feedback In Realistic Environments): Stellar Feedback Explains Cosmologically Inefficient Star Formation}",
    eprint = "1311.2073",
    archivePrefix = "arXiv",
    primaryClass = "astro-ph.CO",
    doi = "10.1093/mnras/stu1738",
    journal = "Mon. Not. Roy. Astron. Soc.",
    volume = "445",
    number = "1",
    pages = "581--603",
    year = "2014"
}

@article{Vogelsberger:2014kha,
    author = "Vogelsberger, Mark and Genel, Shy and Springel, Volker and Torrey, Paul and Sijacki, Debora and Xu, Dandan and Snyder, Gregory F. and Bird, Simeon and Nelson, Dylan and Hernquist, Lars",
    title = "{Properties of galaxies reproduced by a hydrodynamic simulation}",
    eprint = "1405.1418",
    archivePrefix = "arXiv",
    primaryClass = "astro-ph.CO",
    doi = "10.1038/nature13316",
    journal = "Nature",
    volume = "509",
    pages = "177--182",
    year = "2014"
}

@article{Springel:2006vs,
    author = "Springel, Volker and Frenk, Carlos S. and White, Simon D. M.",
    title = "{The large-scale structure of the Universe}",
    eprint = "astro-ph/0604561",
    archivePrefix = "arXiv",
    doi = "10.1038/nature04805",
    journal = "Nature",
    volume = "440",
    pages = "1137",
    year = "2006"
}

@article{Planck:2018vyg,
    author = "Aghanim, N. and others",
    collaboration = "Planck",
    title = "{Planck 2018 results. VI. Cosmological parameters}",
    eprint = "1807.06209",
    archivePrefix = "arXiv",
    primaryClass = "astro-ph.CO",
    doi = "10.1051/0004-6361/201833910",
    journal = "Astron. Astrophys.",
    volume = "641",
    pages = "A6",
    year = "2020",
    note = "[Erratum: Astron.Astrophys. 652, C4 (2021)]"
}

@article{Sales:2022ich,
    author = "Sales, Laura V. and Wetzel, Andrew and Fattahi, Azadeh",
    title = "{Baryonic solutions and challenges for cosmological models of dwarf galaxies}",
    eprint = "2206.05295",
    archivePrefix = "arXiv",
    primaryClass = "astro-ph.GA",
    doi = "10.1038/s41550-022-01689-w",
    journal = "Nature Astron.",
    volume = "6",
    number = "8",
    pages = "897--910",
    year = "2022"
}

@article{Robertson:2016xjh,
    author = "Robertson, Andrew and Massey, Richard and Eke, Vincent",
    title = "{What does the Bullet Cluster tell us about self-interacting dark matter?}",
    eprint = "1605.04307",
    archivePrefix = "arXiv",
    primaryClass = "astro-ph.CO",
    doi = "10.1093/mnras/stw2670",
    journal = "Mon. Not. Roy. Astron. Soc.",
    volume = "465",
    number = "1",
    pages = "569--587",
    year = "2017"
}

@article{Huo:2019yhk,
    author = "Huo, Ran and Yu, Hai-Bo and Zhong, Yi-Ming",
    title = "{The Structure of Dissipative Dark Matter Halos}",
    eprint = "1912.06757",
    archivePrefix = "arXiv",
    primaryClass = "astro-ph.CO",
    doi = "10.1088/1475-7516/2020/06/051",
    journal = "JCAP",
    volume = "06",
    pages = "051",
    year = "2020"
}

@article{Robertson:2016qef,
    author = "Robertson, Andrew and Massey, Richard and Eke, Vincent",
    title = "{Cosmic particle colliders: simulations of self-interacting dark matter with anisotropic scattering}",
    eprint = "1612.03906",
    archivePrefix = "arXiv",
    primaryClass = "astro-ph.CO",
    doi = "10.1093/mnras/stx463",
    journal = "Mon. Not. Roy. Astron. Soc.",
    volume = "467",
    number = "4",
    pages = "4719--4730",
    year = "2017"
}

@article{Weinberger:2019tbd,
    author = {Weinberger, Rainer and Springel, Volker and Pakmor, R{\"u}diger},
    title = "{The Arepo public code release}",
    eprint = "1909.04667",
    archivePrefix = "arXiv",
    primaryClass = "astro-ph.IM",
    doi = "10.3847/1538-4365/ab908c",
    journal = "Astrophys. J. Suppl.",
    volume = "248",
    number = "2",
    pages = "32",
    year = "2020"
}

@article{Springel:2009aa,
    author = "Springel, Volker",
    title = "{E pur si muove: Galiliean-invariant cosmological hydrodynamical simulations on a moving mesh}",
    eprint = "0901.4107",
    archivePrefix = "arXiv",
    primaryClass = "astro-ph.CO",
    doi = "10.1111/j.1365-2966.2009.15715.x",
    journal = "Mon. Not. Roy. Astron. Soc.",
    volume = "401",
    pages = "791",
    year = "2010"
}

@article{Fischer:2022rko,
    author = {Fischer, Moritz S. and Br{\"u}ggen, Marcus and Schmidt-Hoberg, Kai and Dolag, Klaus and Kahlhoefer, Felix and Ragagnin, Antonio and Robertson, Andrew},
    title = "{Cosmological simulations with rare and frequent dark matter self-interactions}",
    eprint = "2205.02243",
    archivePrefix = "arXiv",
    primaryClass = "astro-ph.CO",
    reportNumber = "DESY-22-072",
    doi = "10.1093/mnras/stac2207",
    journal = "Mon. Not. Roy. Astron. Soc.",
    volume = "516",
    number = "2",
    pages = "1923--1940",
    year = "2022"
}

@article{Arido:2024hfk,
    author = "Arido, Cenanda and Fischer, Moritz S. and Garny, Mathias",
    title = "{Simulating realistic self-interacting dark matter models including small and large-angle scattering}",
    eprint = "2410.07175",
    archivePrefix = "arXiv",
    primaryClass = "astro-ph.CO",
    doi = "10.1051/0004-6361/202452551",
    journal = "Astron. Astrophys.",
    volume = "694",
    pages = "A297",
    year = "2025"
}

@article{Fischer:2020uxh,
    author = {Fischer, Moritz S. and Br{\"u}ggen, Marcus and Schmidt-Hoberg, Kai and Dolag, Klaus and Kahlhoefer, Felix and Ragagnin, Antonio and Robertson, Andrew},
    title = "{N-body simulations of dark matter with frequent self-interactions}",
    eprint = "2012.10277",
    archivePrefix = "arXiv",
    primaryClass = "astro-ph.CO",
    reportNumber = "DESY-20-227",
    doi = "10.1093/mnras/stab1198",
    journal = "Mon. Not. Roy. Astron. Soc.",
    volume = "505",
    number = "1",
    pages = "851--868",
    year = "2021"
}

@article{Fischer:2026lwx,
    author = {Fischer, Moritz S. and Wiertel, Marc and Arido, Cenanda and Patil, Yashraj and Ragagnin, Antonio and Dolag, Klaus and Br{\"u}ggen, Marcus and Garny, Mathias and Robertson, Andrew and Schmidt-Hoberg, Kai},
    title = "{The Cosmological Simulation Code OpenGadget3 - Implementation of Self-Interacting Dark Matter}",
    eprint = "2603.10107",
    archivePrefix = "arXiv",
    primaryClass = "astro-ph.IM",
    reportNumber = "DESY-26-034",
    doi = "10.33232/001c.171159",
    month = "3",
    year = "2026"
}

@article{Ibe:2009mk,
    author = "Ibe, Masahiro and Yu, Hai-bo",
    title = "{Distinguishing Dark Matter Annihilation Enhancement Scenarios via Halo Shapes}",
    eprint = "0912.5425",
    archivePrefix = "arXiv",
    primaryClass = "hep-ph",
    doi = "10.1016/j.physletb.2010.07.026",
    journal = "Phys. Lett. B",
    volume = "692",
    pages = "70--73",
    year = "2010"
}

@article{Vogelsberger:2012ku,
    author = "Vogelsberger, Mark and Zavala, Jesus and Loeb, Abraham",
    title = "{Subhaloes in Self-Interacting Galactic Dark Matter Haloes}",
    eprint = "1201.5892",
    archivePrefix = "arXiv",
    primaryClass = "astro-ph.CO",
    doi = "10.1111/j.1365-2966.2012.21182.x",
    journal = "Mon. Not. Roy. Astron. Soc.",
    volume = "423",
    pages = "3740",
    year = "2012"
}

@article{Zavala:2019sjk,
    author = "Zavala, Jes{\'u}s and Lovell, Mark R. and Vogelsberger, Mark and Burger, Jan D.",
    title = "{Diverse dark matter density at sub-kiloparsec scales in Milky Way satellites: Implications for the nature of dark matter}",
    eprint = "1904.09998",
    archivePrefix = "arXiv",
    primaryClass = "astro-ph.GA",
    doi = "10.1103/PhysRevD.100.063007",
    journal = "Phys. Rev. D",
    volume = "100",
    number = "6",
    pages = "063007",
    year = "2019"
}

@article{Slone:2021nqd,
    author = "Slone, Oren and Jiang, Fangzhou and Lisanti, Mariangela and Kaplinghat, Manoj",
    title = "{Orbital evolution of satellite galaxies in self-interacting dark matter models}",
    eprint = "2108.03243",
    archivePrefix = "arXiv",
    primaryClass = "astro-ph.CO",
    doi = "10.1103/PhysRevD.107.043014",
    journal = "Phys. Rev. D",
    volume = "107",
    number = "4",
    pages = "043014",
    year = "2023"
}

@article{Kaplinghat:2015aga,
    author = "Kaplinghat, Manoj and Tulin, Sean and Yu, Hai-Bo",
    title = "{Dark Matter Halos as Particle Colliders: Unified Solution to Small-Scale Structure Puzzles from Dwarfs to Clusters}",
    eprint = "1508.03339",
    archivePrefix = "arXiv",
    primaryClass = "astro-ph.CO",
    doi = "10.1103/PhysRevLett.116.041302",
    journal = "Phys. Rev. Lett.",
    volume = "116",
    number = "4",
    pages = "041302",
    year = "2016"
}

@article{Dolag:2026xkw,
    author = "Dolag, Klaus and others",
    title = "{The OpenGadget3 Code for Cosmological Simulations}",
    eprint = "2609.17658",
    archivePrefix = "arXiv",
    primaryClass = "astro-ph.IM",
    month = "9",
    year = "2026"
}

@article{Springel2021,
  author  = {Springel, Volker and Pakmor, Rüdiger and Zier, Oliver and Reinecke, Martin},
  title   = {Simulating cosmic structure formation with the {GADGET}-4 code},
  journal = {Monthly Notices of the Royal Astronomical Society},
  volume  = {506},
  number  = {2},
  pages   = {2871--2949},
  year    = {2021},
  month   = {Sep},
  doi     = {10.1093/mnras/stab1855}
}

@article{Vogelsberger2012,
  author  = {Vogelsberger, Mark and Zavala, Jesús and Loeb, Abraham},
  title   = {Subhaloes in self-interacting galactic dark matter haloes},
  journal = {Monthly Notices of the Royal Astronomical Society},
  volume  = {423},
  number  = {4},
  pages   = {3740--3752},
  year    = {2012},
  month   = {Jul},
  doi     = {10.1111/j.1365-2966.2012.21182.x}
}

@misc{epub8991,
        volume = {47},
         month = {1},
         title = {State-of-the-Art in Parallel Computing with R},
        author = {Markus Schmidberger and Martin Morgan and Dirk
       Eddelbuettel and Hao Yu and Luke Tierney and Ulrich Mansmann},
          year = {2009},
        series = {tech},
           url = {http://epub.ub.uni-muenchen.de/8991/}
}

@article{Palubski_2024,
doi = {10.1088/1475-7516/2024/09/074},
year = {2024},
month = {sep},
publisher = {IOP Publishing},
volume = {2024},
number = {09},
pages = {074},
author = {Palubski, Igor and Slone, Oren and Kaplinghat, Manoj and Lisanti, Mariangela and Jiang, Fangzhou},
title = {Numerical challenges in modeling gravothermal collapse in Self-Interacting Dark Matter halos},
journal = {Journal of Cosmology and Astroparticle Physics}
}

@article{Navarro1996,
  author = {Navarro, Julio F. and Frenk, Carlos S. and White, Simon D. M.},
  title = {The Structure of Cold Dark Matter Halos},
  journal = {The Astrophysical Journal},
  year = {1996},
  volume = {462},
  pages = {563},
  doi = {10.1086/177173}
}

@article{pdg2022,
  author       = {{Particle Data Group} and Workman, R. L. and Burkert, V. D. and Crede, V. and Klempt, E. and Thoma, U. and Tiator, L. and Agashe, K. and Aielli, G. and Allanach, B. C.},
  title        = {{Review of Particle Physics}},
  journal      = {Progress of Theoretical and Experimental Physics},
  volume       = {2022},
  number       = {8},
  pages        = {083C01},
  year         = {2022},
  doi          = {10.1093/ptep/ptac097}
}

@article{PhysRevLett.84.3760,
  title = {Observational Evidence for Self-Interacting Cold Dark Matter},
  author = {Spergel, David N. and Steinhardt, Paul J.},
  journal = {Phys. Rev. Lett.},
  volume = {84},
  issue = {17},
  pages = {3760--3763},
  numpages = {0},
  year = {2000},
  month = {Apr},
  publisher = {American Physical Society},
  doi = {10.1103/PhysRevLett.84.3760}
}

@article{TULIN20181,
title = {Dark matter self-interactions and small scale structure},
journal = {Physics Reports},
volume = {730},
pages = {1-57},
year = {2018},
note = {Dark matter self-interactions and small scale structure},
issn = {0370-1573},
doi = {https://doi.org/10.1016/j.physrep.2017.11.004},
author = {Sean Tulin and Hai-Bo Yu}
}

@article{Burkert2000,
  author  = {Burkert, Andreas},
  title   = {The Structure and Evolution of Weakly Self-interacting Cold Dark Matter Halos},
  journal = {The Astrophysical Journal},
  volume  = {534},
  number  = {2},
  pages   = {L143--L146},
  year    = {2000},
  doi     = {10.1086/312674}
}

@article{Dave2001,
  author  = {Dav{\'e}, R. and Spergel, D. N. and Steinhardt, P. J. and Wandelt, B. D.},
  title   = {Halo Properties in Cosmological Simulations of Self-Interacting Cold Dark Matter},
  journal = {The Astrophysical Journal},
  volume  = {547},
  number  = {2},
  pages   = {574--589},
  year    = {2001},
  doi     = {10.1086/318417}
}

@article{YangYu2022,
  author  = {Yang, Daneng and Yu, Hai-Bo},
  title   = {Gravothermal evolution of dark matter halos with differential elastic scattering},
  journal = {Journal of Cosmology and Astroparticle Physics},
  volume  = {2022},
  number  = {09},
  pages   = {077},
  year    = {2022},
  doi     = {10.1088/1475-7516/2022/09/077},
  archivePrefix = {arXiv},
  eprint  = {2205.03392},
  primaryClass = {astro-ph.CO}
}

@article{Zhong2023,
  author  = {Zhong, Yi-Ming and Yang, Daneng and Yu, Hai-Bo},
  title   = {The impact of baryonic potentials on the gravothermal evolution of self-interacting dark matter haloes},
  journal = {Monthly Notices of the Royal Astronomical Society},
  volume  = {526},
  number  = {1},
  pages   = {758--770},
  year    = {2023},
  month   = {November},
  doi     = {10.1093/mnras/stad2765}
}

@article{Fischer2024,
  author       = {Fischer, Moritz S. and Dolag, Klaus and Yu, Hai-Bo},
  title        = {Numerical challenges for energy conservation in N-body simulations of collapsing self-interacting dark matter halos},
  journal      = {Astronomy \& Astrophysics},
  volume       = {689},
  page         = {A300},
  year         = {2024},
  doi          = {10.1051/0004-6361/202244980},
  eprint       = {2403.00739},
  archivePrefix= {arXiv},
  primaryClass = {astro-ph.CO}
}

@article{Fischer2025AccurateSIDM,
  author  = {Fischer, Moritz S. and Yu, Hai-Bo and Dolag, Klaus},
  title   = {Accurately simulating core-collapse self-interacting dark matter halos},
  journal = {Astronomy \& Astrophysics},
  year    = {2025},
  volume  = {703},
  pages   = {A234},
  doi     = {10.1051/0004-6361/202556189},
  archivePrefix = {arXiv},
  eprint  = {2506.06269},
  primaryClass = {astro-ph.CO}
}

@misc{Tran:2025promptcusps,
  title         = {The role of prompt cusps in driving the core collapse of SIDM halos},
  author        = {Tran, Vinh and Gilman, Daniel and Delos, M. Sten and Shen, Xuejian and Zier, Oliver and Vogelsberger, Mark and Xu, David},
  year          = {2025},
  eprint        = {2512.00145},
  archivePrefix = {arXiv},
  primaryClass  = {astro-ph.GA},
  doi           = {10.48550/arXiv.2512.00145},
  url           = {https://arxiv.org/abs/2512.00145}
}

@article{Springel2005,
  author        = {Springel, Volker},
  title         = {The Cosmological Simulation Code GADGET-2},
  journal       = {Monthly Notices of the Royal Astronomical Society},
  volume        = {364},
  number        = {4},
  pages         = {1105--1134},
  year          = {2005},
  doi           = {10.1111/j.1365-2966.2005.09655.x},
  eprint        = {astro-ph/0505010},
  archivePrefix = {arXiv}
}

@article{KochanekWhite2000,
  author        = {Kochanek, C. S. and White, Martin},
  title         = {A Quantitative Study of Interacting Dark Matter in Halos},
  journal       = {The Astrophysical Journal},
  volume        = {543},
  number        = {2},
  pages         = {514--520},
  year          = {2000},
  doi           = {10.1086/317149},
  eprint        = {astro-ph/0003483},
  archivePrefix = {arXiv}
}

@article{Yoshida2000,
  author  = {Yoshida, Naoki and Springel, Volker and White, Simon D. M. and Tormen, Giuseppe},
  title   = {Weakly Self-Interacting Dark Matter and the Structure of Dark Halos},
  journal = {The Astrophysical Journal},
  volume  = {544},
  number  = {2},
  pages   = {L87--L90},
  year    = {2000},
  doi     = {10.1086/317306}
}

@article{Rocha2013,
  author        = {Rocha, Miguel and Peter, Annika H. G. and Bullock, James S. and Kaplinghat, Manoj and Garrison-Kimmel, Shea and Onorbe, Jose and Moustakas, Leonidas A.},
  title         = {Cosmological Simulations with Self-Interacting Dark Matter I: Constant Density Cores and Substructure},
  journal       = {Monthly Notices of the Royal Astronomical Society},
  volume        = {430},
  number        = {1},
  pages         = {81--104},
  year          = {2013},
  doi           = {10.1093/mnras/sts514},
  eprint        = {1208.3025},
  archivePrefix = {arXiv},
  primaryClass  = {astro-ph.CO}
}

@article{Mace:2024uze,
    author = "Mace, Charlie and Zeng, Zhichao Carton and Peter, Annika H. G. and Du, Xiaolong and Yang, Shengqi and Benson, Andrew and Vogelsberger, Mark",
    title = "{Convergence tests of self-interacting dark matter simulations}",
    eprint = "2402.01604",
    archivePrefix = "arXiv",
    primaryClass = "astro-ph.GA",
    doi = "10.1103/PhysRevD.110.123024",
    journal = "Phys. Rev. D",
    volume = "110",
    number = "12",
    pages = "123024",
    year = "2024"
}

@article{Fischer2021,
  author        = {Fischer, Moritz S. and Brüggen, Marcus and Schmidt-Hoberg, Kai and Dolag, Klaus and Kahlhoefer, Felix and Ragagnin, Antonio and Robertson, Andrew},
  title         = {N-body Simulations of Dark Matter with Frequent Self-Interactions},
  journal       = {Monthly Notices of the Royal Astronomical Society},
  volume        = {505},
  number        = {1},
  pages         = {851--868},
  year          = {2021},
  doi           = {10.1093/mnras/stab1198},
  eprint        = {2012.10277},
  archivePrefix = {arXiv},
  primaryClass  = {astro-ph.CO}
}

@article{Zier2026,
  author  = {Zier, Oliver and Shen, Xuejian and Tran, Vinh and Rosenlyst, Martin and Vogelsberger, Mark and Liu, Rongrong},
  title   = {A Novel Implementation of Self-Interacting Dark Matter in {AREPO}},
  journal = {Monthly Notices of the Royal Astronomical Society},
  year    = {2026},
  month   = {September},
  doi     = {10.1093/mnras/stag1674}
}

@article{Hopkins:mnras,
    author = {Hopkins, Philip F.},
    title = {A new class of accurate, mesh-free hydrodynamic simulation methods},
    journal = {Monthly Notices of the Royal Astronomical Society},
    volume = {450},
    number = {1},
    pages = {53-110},
    year = {2015},
    month = {06},
    issn = {0035-8711},
    doi = {10.1093/mnras/stv195},
    url = {https://doi.org/10.1093/mnras/stv195},
    eprint = {https://academic.oup.com/mnras/article-pdf/450/1/53/18507840/stv195.pdf},
}

\end{document}